%% file: main.tex
\documentclass{article}
\usepackage{preprint,times}

\input{math_commands.tex}

\usepackage{hyperref}
\usepackage{url}
\usepackage{booktabs}
\usepackage{graphicx}
\usepackage{amsmath}
\usepackage{placeins}

\newcommand{\model}{CREST}

\title{\model: Contrastive Metric Learning for Perturbation Modeling and Retrieval}

\author{An Wang\thanks{Work completed while employed at Genentech.} \\
Department of Applied Mathematics and Statistics\\
Johns Hopkins University\\
Baltimore, MD, USA\\
\texttt{awang87@jhu.edu} \\
\AND
David Richmond \\
Genentech Research and Early Development\\
Genentech, Inc., South San Francisco, CA, USA \\
\texttt{richmond.david@gene.com} \\
\AND
Meena Subramaniam\thanks{Corresponding authors.} \quad Alexander P. Wu\footnotemark[2] \\
Genentech Research and Early Development\\
Genentech, Inc., South San Francisco, CA, USA \\
\texttt{subramaniam.meena@gene.com, wu.alexander@gene.com} \\
}

\begin{document}

\maketitle

\begin{abstract} 

In target and drug discovery, the vast combinatorial space of genetic and compound perturbations makes exhaustive screening intractable, positioning 
candidate retrieval -- the \emph{in silico} prioritization of promising conditions for physical validation -- as a central practical application.
Yet current models frequently fail to rank candidates reliably across unseen cellular contexts, suffering from mode collapse, a behavior encouraged by pointwise reconstruction losses that lack geometric constraints to separate distinct perturbation signatures.
We present \model\ (Contrastive Retrieval of Expression State Transitions), a metric learning framework that co-embeds context-conditioned perturbation queries and measured transcriptional responses via contrastive alignment, learning a shared geometry that separates distinct conditions for similarity-based candidate ranking.
On LINCS L1000 profiles, \model\ substantially outperforms all evaluated baselines on candidate retrieval under cell line holdout, and as context diversity scales to 92 cell line-modality pairs, \model\ exhibits near-linear gains in retrieval, while capacity-matched pointwise models remain nearly flat.
Beyond candidate ranking, \model's discriminative space flexibly extends to transcriptional response prediction: retrieving nearest-neighbor reference profiles for unseen queries yields response estimates that match or outperform dedicated models.
Moreover, \model\ extends natively to multi-context single-cell Perturb-seq: on a recently released benchmark for inverse perturbation retrieval across unseen contexts, it significantly outperforms $12$ of $13$ baselines and achieves near-parity with the top method despite training on fewer cellular contexts.
Overall, \model\ highlights contrastive metric learning as an effective, scalable foundation for candidate prioritization and perturbation response prediction within a single geometric framework.

\end{abstract}

\section{Introduction}

Identifying perturbations that induce specific phenotypic responses in cells is a fundamental challenge in target and drug discovery. 
While recent advances in high-throughput screening enable transcriptomic profiling of large-scale chemical and genetic perturbations \citep{replogle2022perturbseq,nadig2025perturbatlas,zhang2025tahoe}, profiling the full combinatorial space of perturbations and cellular contexts remains intractable.
In practice, the primary operational goal of predictive modeling in this setting is candidate prioritization: using \textit{in silico} models to rank and filter the combinatorial perturbation–context space down to a small, tractable set of high-confidence candidates for physical validation \citep{rood2024toward, dimitrov2026interpretation}.

Driven by this objective, candidate retrieval and ranking have emerged as core evaluation benchmarks alongside response reconstruction \citep{wu2026perturbench, roohani2025virtual}.
While recent analyses emphasize that virtual cell models are hindered by limited context coverage \citep{Dibaeinia2026}, prominent benchmarking frameworks such as PerturBench \citep{wu2026perturbench}, Systema \citep{systema}, and the Virtual Cell Challenge \citep{roohani2025virtual} reveal a deeper structural failure: current models routinely underperform simple baselines on retrieval and ranking tasks due to mode collapse, generating predictions that are nearly indistinguishable across perturbations or contexts \citep{wu2026perturbench,systema}.

We reason that this prioritization failure stems in part from the dominant training paradigm.
Despite architectural differences, many existing methods optimize pointwise reconstruction losses that score each prediction in isolation \citep{dimitrov2026interpretation}.
Such objectives impose no geometric constraints to separate distinct perturbation--context signatures,
making mode collapse a valid global optimum of the training objective.
Indeed, a parallel line of benchmarking focusing on transcriptional response prediction showed that deep architectures frequently fail to reliably outperform a trivial training set mean baseline on standard reconstruction metrics \citep{ahlmann2025deep, kernfeld2025comparison, csendes2025benchmarking}.

Addressing this limitation requires re-centering model design on candidate discrimination and ranking rather than unconstrained profile reconstruction.
To this end, we introduce \model\ (\underline{C}ontrastive \underline{R}etrieval of \underline{E}xpression \underline{S}tate \underline{T}ransitions), a metric learning framework tailored for perturbation candidate prioritization.
Rather than directly regressing expression vectors, \model\ co-embeds perturbation--context queries and measured transcriptional responses into a shared latent metric space optimized via contrastive alignment.
A context-conditioned query encoder pulls together matched perturbation--context and response pairs while pushing mismatched pairs apart.
The resulting representation space is a metric over perturbation--context pairs, reducing candidate prioritization to a comparison of distances within it.

As a proof-of-concept, we instantiate \model\ on post-perturbation LINCS L1000 transcriptional profiles from CMap \citep{subramanian2017l1000},
which spans dozens of cell lines and unifies genetic and compound perturbations in a single harmonized resource.
In addition to direct candidate retrieval, \model\ enables transcriptional response prediction by retrieving and aggregating measured reference profiles.
Our contrastive formulation is data-agnostic and extends naturally to higher-resolution scRNA-seq readouts, such as multi-context single-cell atlases.

Our contributions are as follows:

\begin{itemize}
  \item \textbf{A metric learning framework for candidate prioritization.} We formulate perturbation modeling as metric learning over perturbation--context inputs and transcriptional responses, moving beyond pointwise regression.
  Contrastive alignment against an interpretable linear response projector overcomes mode collapse and enables similarity-based candidate ranking, substantially outperforming all evaluated baselines on zero-shot retrieval under cell line holdout.
  Crucially, the learned space organizes around functional biology rather than context artifacts, reliably matching active compounds to queried gene knockouts and clustering shared mechanisms of action (MoAs) across diverse contexts.

  \item \textbf{Transcriptional prediction.} Without a regression decoder, \model\ predicts responses for unseen conditions by retrieving nearest neighbors from a reference atlas in the learned metric space, outperforming competing methods across genetic and compound perturbations.
  
  \item \textbf{Scaling models with context diversity.} Across nested subsets of $7$ to $92$ training cell line--modality pairs, \model\ exhibits near-linear improvement in retrieval, whereas alternative contrastive encoders, non-neural regressors, and capacity-matched pointwise models show shallow or flat improvement, indicating that converting context diversity into retrievable structure depends on both the contrastive objective and the context-conditioned encoder.

  \item \textbf{Single-cell perturbation retrieval.} \model\ extends natively to multi-context single-cell Perturb-seq and significantly outperforms $12$ of $13$ competing baselines on perturbation retrieval across unseen cell lines, stimulation states, and human donors, achieving near-parity with the top-scoring method despite training on fewer cellular contexts.
\end{itemize}

\section{Method}
\label{sec:method}

\begin{figure}[t]
\centering
\includegraphics[width = 1.\linewidth]{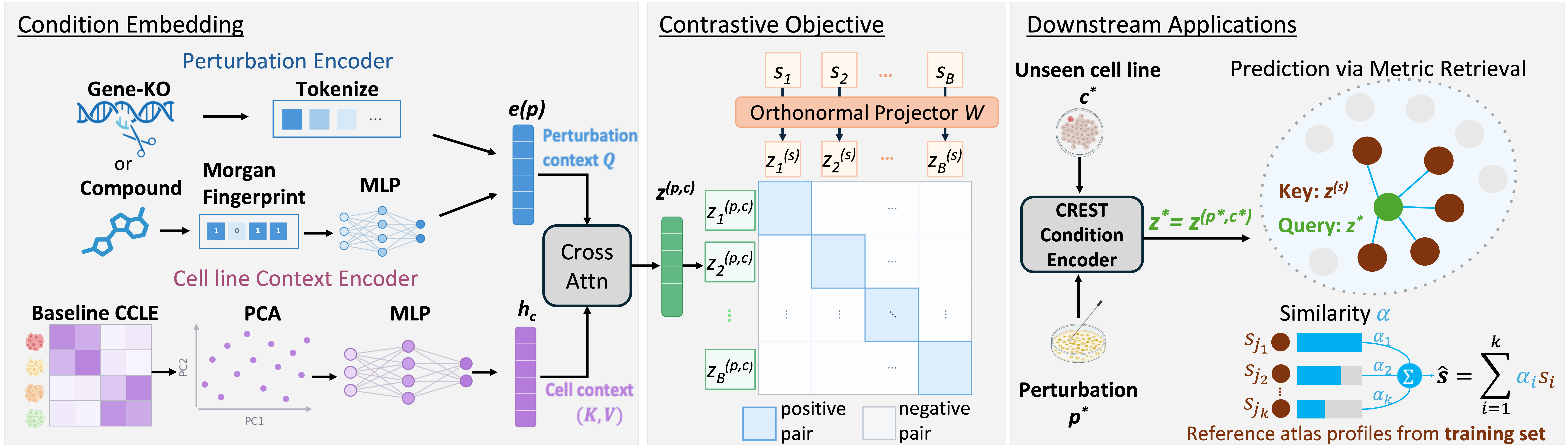}
\caption{\textbf{\model\ is a contrastive metric learning framework for perturbation modeling.} A perturbation encoder and a cell line context encoder are fused by a cross-attention conditioner into a query representation $z^{(p,c)}$; an orthonormal projector maps measured responses into the same space; a symmetric contrastive objective aligns query embeddings with response representations; and prediction is softmax-weighted nearest-neighbor retrieval over a reference atlas of measured responses, unifying training, candidate prioritization, and response evaluation within a single geometry. }
\label{fig:arch}
\end{figure}

\subsection{Problem formulation}
\label{sec:problem}
We consider perturbation screens measured across multiple cellular contexts. Each observation is a triple $(p,c,s)$, where $p$ denotes a perturbation, such as a genetic knockout or a small molecule treatment, $c$ denotes the cellular context, and $s \in \mathbb{R}^{G}$ represents the resulting $G$-dimensional transcriptional response signature. Each cell line is featurized by a context vector derived from its baseline unperturbed expression profile. We study a cell line holdout setting: given a perturbation $p$ and an unseen cellular context $c$, the goal is to rank and retrieve candidate responses by their compatibility with $(p,c)$ and use the retrieved profiles to predict the transcriptional response $\hat{s}$.

Rather than directly learning a pointwise mapping $(p,c) \mapsto s$, we map conditions $(p,c)$ to query embeddings $z^{(p,c)} \in \mathbb{R}^d$ and measured responses $s$ to projections $z^{(s)} = Ws \in \mathbb{R}^d$ (Section~\ref{sec:model}), aligning matched pairs via a contrastive objective (Section~\ref{sec:objective}). The resulting metric space naturally reduces candidate prioritization to similarity-based ranking via cosine similarity. It further enables response prediction via softmax-weighted top-$k$ retrieval from a reference atlas $\mathcal{R}$ (Section~\ref{sec:knn}).

\subsection{Encoder architectures}
\label{sec:model}

\paragraph{Perturbation encoder.}
The perturbation encoder maps $p$ to an embedding $e \in \mathbb{R}^{d}$ using perturbation modality-specific input branches.
For a gene knockout (KO), $e(p)$ is a trainable token embedding vector indexed from a learned lookup table, whereas for a small molecule treatment, $e(p)$ is an MLP trained on top of a Morgan fingerprint representation (2048 bits, radius $r= 3$)~\citep{rogers2010ecfp}.
In each case, $e(p)$ is $L^2$ normalized prior to context conditioning, yielding $\tilde{e}(p)$.

\paragraph{Cell line context encoder.}
A cellular context $c$ is featurized from its baseline gene expression profile $x_c$ into a context representation $h_c = \mathrm{MLP}(x_c)$.

Baseline gene expression provides the primary bridge across biological contexts, enabling \model\ to position unobserved cell lines relative to the screened panel based on underlying transcriptional similarity. Complete preprocessing and architectural specifications are provided in Appendix~\ref{app:data}.

\paragraph{Gated cross-attention conditioner.}
To capture context-dependent perturbation effects, the perturbation embedding is conditioned on the cell line context vector $h_c$ (Figure~\ref{fig:arch}). We partition $h_c$ into $m=64$ sub-vectors $h^{(1)},\dots,h^{(m)}$ and project each via a shared linear map $U$ to construct context tokens $T(h_c) = [\,U h^{(1)};\,\dots;\,U h^{(m)}\,] \in \mathbb{R}^{m \times d}$. A cross-attention module~\citep{vaswani2017attention} then treats the normalized perturbation embedding $\tilde{e}(p)$ as the query and the context tokens $T(h_c)$ as keys and values. The resulting context shift is scaled by a learned scalar gate $g$ and added back to the base perturbation embedding:
\begin{equation}
  z^{(p,c)} \;=\; \tilde{e}(p) \;+\; g \cdot \mathrm{CrossAttn}\!\big(\,\mathrm{query}=\tilde{e}(p),\;\;
  \mathrm{key}=\mathrm{value}=T(h_c)\,\big).
  \label{eq:conditioner}
\end{equation}
Initializing $g=0$ (ReZero residual; \citealp{bachlechner2021rezero}) ensures that $z^{(p,c)}$ begins as an unconditioned perturbation embedding $\tilde{e}(p)$, incorporating cellular context only to the extent that it improves contrastive alignment. $\tilde{e}(p)$ captures the perturbation effect shared across contexts, while the gated cross-attention term isolates the context-dependent variation across cell lines.

\paragraph{Orthonormal response projector.}
Transcriptional responses are mapped into the shared representation space via a linear projection $z^{(s)} = Ws$, where $W \in \mathbb{R}^{d \times G}$ has orthonormal rows, enforced through a Householder parametrization~\citep{mhammedi2017householder}. 
Geometrically, $W$ projects response signatures $s \in \mathbb{R}^G$ onto $\text{row}(W)$ before applying an exact isometry into $\mathbb{R}^d$, filtering out variation in $\text{null}(W)$ while preserving inner products and norms of the retained signals (Appendix~\ref{app:response_geometry}). The projector also provides an interpretable measure of gene contribution: $(W^\top W)_{g,g}=\|W_{:,g}\|_2^2$ quantifies gene $g$'s rotation-invariant contribution to the learned response subspace.

\subsection{Contrastive alignment objective}
\label{sec:objective}

Given a minibatch $\{(p_i,c_i,s_i)\}_{i=1}^{B}$, let 
$z^{(p,c)}_i$ be the query embedding for the $i$th perturbation--context pair, and let $z^{(s)}_i$ denote the embedding of its corresponding response projection $z^{(s)}_i = Ws_i$. We define the temperature-scaled cosine similarity between query $i$ and response $j$ as $\sigma_{ij} = \cos(z^{(p,c)}_i, z^{(s)}_j) / \tau$ for $i,j \in \{1,\ldots,B\}$. The temperature $\tau$ is a learnable scalar initialized to $\log(\tau_0)=-2$. The symmetric InfoNCE alignment loss \citep{oord2018cpc} is
\begin{equation}
  \mathcal{L}_{\mathrm{align}}
  \;=\;
  -\frac{1}{2B}\sum_{i=1}^{B}
  \left[
    \log\frac{e^{\sigma_{ii}}}{\sum_{j=1}^{B} e^{\sigma_{ij}}}
    \;+\;
    \log\frac{e^{\sigma_{ii}}}{\sum_{j=1}^{B} e^{\sigma_{ji}}}
  \right].
  \label{eq:infonce}
\end{equation}
This objective promotes each matched query--response pair $(z^{(p,c)}_i, z^{(s)}_i)$ over mismatched pairs in both the query-to-response and response-to-query directions, directly optimizing the cosine geometry for both response retrieval and candidate prioritization. 

\subsection{Prediction via metric retrieval}
\label{sec:knn}

For response prediction, we construct a reference atlas $\mathcal{R} = \{(s_j, z^{(s)}_j)\}_{j=1}^{N}$ of measured training responses $s_j$ and their corresponding response embeddings $z^{(s)}_j$. Given an unseen query $(p^\ast,c^\ast)$ with query embedding $z^\ast = z^{(p^\ast, c^\ast)}$, we retrieve the top-$k$ responses by cosine similarity and predict $\hat{s}$ as a softmax-weighted combination of the top-$k$ retrieved responses (Appendix~\ref{app:data}):
\begin{equation}
  \mathcal{N}_k
  =
  \underset{j\in\mathcal{R}}{\mathrm{top}\text{-}k}\;
  \cos(z^\ast, z^{(s)}_j),
  \qquad
  \hat{s}(p^\ast,c^\ast)
  =
  \sum_{j\in\mathcal{N}_k}
  \frac{\exp\!\big(\cos(z^\ast, z^{(s)}_j)/T\big)}
       {\sum_{j'\in\mathcal{N}_k}
        \exp\!\big(\cos(z^\ast, z^{(s)}_{j'})/T\big)}
  s_j.
  \label{eq:knn}
\end{equation}

\section{Related Work}
\label{sec:related}
A growing family of models aims to predict transcriptional responses to perturbations as its primary end goal, aiming to reconstruct gene expression profiles across biological contexts. These include specialized models such as State~\citep{state}, Stack~\citep{stack}, HyperMap~\citep{hypermap}, TxPert~\citep{txpert}, X-Cell~\citep{xcell}, and PRESAGE~\citep{presage}, as well as tabular foundation models~\citep{palla2026tabular,qu2026tabiclv2}.
To train these predictors, standard pointwise objectives like mean squared error (MSE) frequently suffer from signal dilution, where sparse, perturbation-specific differentially expressed genes (DEGs) are swamped by background variation, causing models to default to uninformative mean predictions and mode collapse~\citep{wu2026perturbench}.
To counter this failure mode, \citet{mejianeedles} proposed DEG-aware objectives such as weighted MSE (wMSE), which scale gene-level errors by differential expression specificity to focus optimization on profile-separating signatures and reduce mode collapse.

Despite these methodological advances in response reconstruction, recent benchmark evaluations demonstrate that low reconstruction error on pointwise metrics does not guarantee faithful recovery of context-specific, discriminative signatures essential for candidate prioritization~\citep{wu2026perturbench,systema}. 
While effective prioritization hinges on capturing how perturbation responses diverge across cellular contexts, pointwise regression objectives evaluate predictions strictly in isolation. Without cross-condition comparison during training, these models can struggle to impose the geometric structure necessary to distinguish and rank competing perturbations.

By directly enforcing relative distances, contrastive learning provides a natural mechanism to structure this geometry. While contrastive frameworks such as MoCoP~\citep{nguyen2023molecule}, CLOOME~\citep{sanchez2023cloome}, MolPhenix~\citep{fradkin2024molecules}, PhenoCompass~\citep{wu2026virtual}, and CellCLIP~\citep{lu2026cellclip} align multimodal biological states, most operate on unconditioned representations and image-based readouts. Although PertOmni~\citep{liu2026learning} uniquely aligns perturbation representations with transcriptional readouts and incorporates cellular context, it relies on textual descriptions rather than measured biological readouts to represent cellular backgrounds.
In concurrent work, ExPert applies deep metric learning for the inverse task of inferring which perturbation produced an observed cell state, but assigns each perturbation a single prototype shared across contexts, capturing the effect common to all contexts rather than modeling how it is modulated by cellular background~\citep{Schwartz2026}.
In computer vision and multimodal machine learning, context-conditioned contrastive models address analogous challenges by conditioning query tokens on instance-level context features prior to contrastive alignment~\citep{zhou2022conditional,rao2022denseclip}. \model\ bridges these paradigms: we leverage a context-conditioned query encoder that uses gated cross-attention to dynamically modulate perturbation embeddings with cellular context, enabling direct contrastive alignment against measured transcriptional responses in a shared metric space tailored for candidate prioritization.

\section{Results}
\label{sec:results}

\subsection{Training data and evaluations}
\label{sec:eval}
We assess \model's ability to generalize to unobserved cellular contexts by training it on a curated dataset derived from preprocessed LINCS L1000 transcriptional response profiles (Level 5) \citep{subramanian2017l1000}, featurized as moderated $z$-score signatures across $G = 10{,}174$ genes, spanning the 978 directly measured landmark genes alongside 9,196 computationally inferred genes. The dataset comprises $130{,}554$ distinct perturbation--context pairs, spanning $5{,}140$ CRISPR gene KO and $9{,}665$ compound perturbations profiled across $91$ cell lines. The cell lines are partitioned into five distinct data splits, each of which features $87$ training lines, one validation line, and three held-out test lines (Appendix~\ref{app:data}). Test cell lines were selected to be those that profiled at least $4{,}000$ gene KO and $1{,}000$ compound perturbations. All compound perturbations in the dataset were profiled at a uniform dose and duration ($10\,\mu\text{M}$ for $24\text{ hours}$).
Because representation learning, candidate retrieval, and transcriptional response estimation share a single underlying metric space, we assess model performance along two complementary axes: (1) retrieval metrics to characterize the discriminative structure of the learned geometry and (2) perturbation prediction metrics to measure transcriptional response fidelity.

\paragraph{Retrieval metrics.} To evaluate retrieval accuracy, we query a desired transcriptional response against a pool of candidate conditions to retrieve the true underlying perturbation--context identity that induces the response. Performance is measured using Retrieval@$k$, defined as the proportion of queries for which the ground-truth condition ranks within the top $k$ candidates (Appendix~\ref{app:baselines}).

We evaluate candidate retrieval across three tasks. Condition Retrieval queries a measured response against $1{,}000$ candidate conditions consisting of $1$ true match plus $999$ negative test pairs sampled uniformly from held-out profiles. Perturbation Retrieval tests perturbation selection within a specific cell line by querying a measured response against $1{,}000$ candidate perturbations screened in that cell line. Finally, Context Retrieval queries a measured response against candidate conditions $(p, c')$ spanning all test cell lines $c'$ to assess whether the model isolates context-specific effects.

\paragraph{Perturbation prediction metrics.} To evaluate transcriptional response predictions, we adopt the Pearson $\Delta$ correlation, a metric introduced in the Systema framework~\citep{systema} to emphasize perturbation-specific effects by removing context-baseline expression shifts. For each test profile, we isolate the perturbation-specific response by subtracting the within-context reference mean and calculate the Pearson correlation between predicted and measured shifts. Pearson $\Delta$ correlations are calculated across the full $10{,}174$-gene output space, averaged across perturbations, and macro-averaged over test cell lines. We also adopt the discrimination rank metric (i.e. transposed-rank metric) proposed by PerturBench to evaluate mode collapse \citep{wu2026perturbench}. For a given perturbation, this metric measures the normalized rank of the predicted response relative to all other ground-truth profiles within the same cell line and perturbation modality. A score of $0$ indicates an ideal match, whereas $0.5$ corresponds to the expected performance of a random predictor.

\paragraph{Baseline models.} We benchmark \model\ against: (1) architecturally matched backbone models trained with mean squared error (MSE) or the DEG-aware weighted MSE (wMSE) objective proposed in \citet{mejianeedles}; (2) a matched contrastive model featuring text embeddings inspired by PertOmni (PertOmni-style encoder,~\citealp{liu2026learning}); (3) non-neural regressors (ridge regression~\citep{hoerl1970ridge}, random forest~\citep{breiman2001rf}, and XGBoost~\citep{chen2016xgboost}); (4) a PCA-$k$NN baseline that applies \model's softmax-$k$NN readout to principal components of the regressors' input features; (5) the Latent Additive baseline model from \cite{wu2026perturbench}; (6) a tabular foundation model (TabICL) \citep{palla2026tabular}; and (7) two context-agnostic reference predictors -- the training set per-perturbation mean response (per-perturbation mean) and global training set mean response (global perturbation mean). Full baseline specifications are detailed in Appendix~\ref{app:baselines}. 

\subsection{\model\ enhances candidate retrieval across unseen contexts}
\label{sec:results-retrieval}
To support effective candidate prioritization across unseen cellular contexts, \model\ constructs a shared metric space designed to resolve subtle biological variations.  We first evaluate whether contrastive metric learning successfully structures the embedding space along the three aforementioned retrieval axes (Table~\ref{tab:retrieval}).
\model's performance across all three tasks substantially exceeds random expectation, with condition and perturbation retrieval accuracy surpassing random chance by over $55\times$.
These strong hit rates confirm that \model\ avoids mode collapse, successfully mapping distinct perturbation--context pairs into separable regions of the shared embedding space.
In comparison, the architecturally identical variants trained with pointwise losses (MSE and wMSE), alternative contrastive encoder models, and remaining baselines exhibit markedly lower accuracy.
These models exceed chance on condition and perturbation retrieval by a much smaller margin ($4.8$--$21.0\times$) and remain near chance on context retrieval.
Across both the condition and perturbation retrieval tasks, \model\ outperforms the next-best baseline, the PertOmni-style encoder, by at least $2.6\times$ and every other baseline by at least $3.0\times$ (one-sided Wilcoxon signed-rank test, Holm-corrected $p < 10^{-3}$).
These trends hold across both perturbation modalities as well as across different hyperparameter configurations, with particularly pronounced gains on gene KOs (Appendix~\ref{app:retrieval},~\ref{app:hyperparameters}). 
A similar advantage emerges under strict out-of-distribution compound splits: when retrieving structurally dissimilar, unseen compounds, \model\ consistently matches or outperforms competing baselines, though generalization on this challenging task remains modest across all methods (one-sided Wilcoxon signed-rank test, Holm-corrected $p < 0.06$; Appendix~\ref{app:compound_generalization}).
Furthermore, examining \model's generalization across cellular contexts shows that performance is positively associated with biological proximity. Across the held-out cell lines, \model's Condition Retrieval@10 is positively correlated with each line's baseline expression similarity to its nearest training line (Pearson $r=0.78$, Appendix~\ref{app:cell_similarity}).

\input{tables/retrieval}

\subsection{\model\ structures its embedding space around functional biology}

By explicitly contrasting perturbation outcomes, \model's objective encourages the embedding space to preserve shared biological signatures.
Indeed, gene set enrichment analysis of the response projector weights, $W$, reveals that \model\ prioritizes specific phenotypic processes (e.g., kinase activity regulation, cell-cycle progression), while down-weighting common-mode processes (e.g., cytoplasmic translation) (Table~\ref{tab:interpretability}a, Appendix~\ref{app:encoder_interpretability}). This weighting of signatures is reflected in the local geometry: compounds sharing a MoA align more closely across contexts (paired $t$-test, Holm-corrected $p < 10^{-3}$), suggesting that \model\ retains shared mechanistic similarity across cellular contexts rather than being dominated by context-specific variation (Figure~\ref{fig:moa_coherent_umap}, Table~\ref{tab:interpretability}b, Appendix~\ref{app:moa_coherence}).

Beyond clustering compounds by MoA, this biologically grounded space enables candidate prioritization across perturbation modalities to identify distinct interventions that elicit shared  effects. For test set gene KOs that have corresponding target-annotated compounds, we evaluated whether \model\ could identify the matching compounds given only the gene KO's transcriptional profile (Appendix~\ref{app:drug_target}). \model\ achieved the highest Retrieval@100 and mean reciprocal rank (MRR) (one-sided Wilcoxon signed-rank test, Holm-corrected $p < 10^{-3}$, Table~\ref{tab:interpretability}c).
Crucially, matching on-target compounds to gene KO profiles requires bridging structural and technical disparities between genetic and compound perturbations across contexts. Whereas competing baselines struggle to harmonize both modalities, \model\ aligns them via convergent transcriptional outcomes, suggesting that its geometry reflects conserved biological mechanisms rather than modality-specific artifacts.

\input{tables/interpretability}

\input{figures/fig_moa_coherent_umap}

\subsection{\model\ enables cross-context transcriptional response prediction}
\label{sec:results-prediction}
We next evaluate whether \model's discriminative metric space enables accurate transcriptional response predictions when paired with non-parametric metric retrieval (Section~\ref{sec:knn}, Table~\ref{tab:systema_main}).
\model\ achieves the highest Pearson $\Delta$ correlation in both modalities, outperforming all baseline models except random forests and XGBoost by at least $10\%$ on gene KOs and $19\%$ on compounds (one-sided Wilcoxon signed-rank test, Holm-corrected $p < 0.01$ for all baselines except XGBoost). These improvements are preserved when restricting the evaluation to the $978$ directly measured L1000 landmark genes (one-sided paired Wilcoxon signed-rank test, Holm-corrected $p < 0.01$) and across cell lines (Appendix~\ref{app:systema_landmark},~\ref{app:percell}).
Consistent with our retrieval results, \model's Pearson $\Delta$ correlation across held-out cell lines exhibits a strong positive association with each line's baseline expression similarity to its nearest training line (Pearson $r=0.93$, Appendix~\ref{app:cell_similarity_pearson}). On discrimination rank, \model\ substantially outperforms every other trained model except PCA-$k$NN on gene KOs, with which it is tied (one-sided Wilcoxon signed-rank test, Holm-corrected $p < 10^{-3}$; PCA-$k$NN on gene KOs Holm-corrected $p = 0.80$). 
Moreover, \model\ is the only method that exceeds the per-perturbation mean on Pearson $\Delta$ in both modalities (Holm-corrected $p = 3.4\times10^{-4}$), although the latter remains slightly lower on discrimination rank. Every baseline model fails for at least one perturbation modality, highlighting their failure to capture meaningful context-specific variation.
Other representations (PertOmni-style encoder, PCA-$k$NN, matched backbones) combined with the same softmax-$k$NN approach underperform \model\ (one-sided paired Wilcoxon signed-rank test, Holm-corrected $p < 10^{-3}$; Table~\ref{tab:systema_main}, Appendix~\ref{app:knn_readouts}), so \model's advantage does not stem solely from this $k$NN-based predictor.

Together, these results further show that contrastive metric learning prevents representation collapse by organizing context-dependent responses into a discriminative geometry across unseen cell lines. Even without a reconstruction loss, \model\ translates this geometry into accurate transcriptional predictions via non-parametric reference atlas lookup. Specifically, \model\ often recovers the queried perturbation across cell lines as its nearest atlas match ($99\%$ and $53\%$ for gene KO and compound, respectively), while top-$50$ neighbor sets remain perturbation-specific across unseen contexts rather than confounded by cell line identity (Appendix~\ref{app:atlas_coverage}).

\input{tables/systema_main}

\subsection{Retrieval quality and predictive accuracy scale with context diversity}
\label{sec:results-scale}

To evaluate how \model\ and the baseline methods scale with context diversity, we train on nested subsets of $7$ to $92$ training cell line--modality pairs, always retrieving from the full reference atlas so that gains reflect the quality of the representations rather than atlas coverage (Appendix~\ref{app:impl_scaling}).
\model\ outperforms each competing method at every training size on the retrieval, gene KO--compound matching, and transcriptional response prediction tasks (Figure~\ref{fig:scaling}, Appendix~\ref{app:scalegenesets}).
Crucially, \model\ achieves a substantially steeper scaling trajectory than any baseline: on Condition Retrieval@10, \model\ scales near-linearly from $0.101$ to $0.582$, whereas alternative contrastive encoders, non-neural regressors, and capacity-matched pointwise models show shallow or nearly flat improvement.
\model\ is also sample-efficient: trained on just 26 of the 92 training pairs (28\%), it already exceeds every baseline trained on all pairs in Condition Retrieval@10 and gene KO–compound matching. Beyond total sample size, how data are allocated also plays a role: at a fixed number of training observations, spreading perturbations across more cell lines can improve retrieval, although observing each perturbation in more cell lines has a larger impact (Appendix~\ref{app:diversity}).

\input{figures/fig_scaling}

\subsection{\model\ generalizes to single-cell Perturb-seq retrieval}
\label{sec:perturbench_expert}

To demonstrate that contrastive metric learning extends natively beyond bulk L1000 assays to noisy single-cell readouts, we evaluate \model\ on the multi-context Perturb-seq inverse perturbation retrieval benchmark of \citet{Schwartz2026}. Given up to $10$ perturbed cells from a dataset held out of training (an unseen cell line, cell type, stimulation state, or human donor), the task is to rank the true CRISPRi perturbation among $1{,}157$ candidates. We train \model\ on one condition-level response profile per perturbation and dataset across $20$ datasets in the corpus, representing cellular context via control-cell pseudobulks. Unlike ExPert, our training set excludes the two X-Atlas datasets (HCT116 and HEK293T)~\citep{huang2025x}. We report results across all $10$ folds that hold out at least one of these $20$ datasets, evaluating every baseline on the exact same query groups as ExPert (Appendix~\ref{app:expert_bench}).

On held-out datasets, \model\ reaches a Recall@10 of $0.395$ ($46\times$ chance) and an MRR of $0.291$---$2.0\times$ the Recall@10 of the strongest non-ExPert baseline (per-dataset RNA fingerprinting)---and outperforms each of these twelve baselines in all $10$ folds on every metric (one-sided Wilcoxon signed-rank test, Holm-corrected $p < 0.01$; Table~\ref{tab:expert_fig2a}). Only ExPert achieves higher average performance (Recall@10 $0.460$, MRR $0.354$), though \model\ still outperforms ExPert in $2$--$3$ of the $10$ folds (Appendix~\ref{app:expert_bench}). Moreover, both methods rank the full candidate list similarly well (AUROC $0.820$ vs.\ $0.838$), with ExPert's advantage concentrated at the very top of the ranking (Recall@1 0.234 vs. 0.295). Several differences in training data and model design favor ExPert: its corpus includes the two genome-wide X-Atlas screens (HCT116 and HEK293T), which contribute $3.1$ million of its $19.5$ million training cells ($16\%$) and two of its twelve cellular contexts.
Achieving near-parity with ExPert and consistently outperforming twelve other baselines under this reduced training corpus underscores \model's strong promise as a scalable framework for perturbation retrieval across multi-context single-cell Perturb-seq screens.

\input{tables/expert_fig2a_main}

\section{Discussion and Conclusion}
Prioritizing candidate perturbations and predicting their responses across unobserved cellular contexts are central challenges in target and drug discovery.
\model\ demonstrates that reformulating this problem as contrastive metric learning yields a shared geometry for candidate prioritization and perturbation response prediction.
Empirically, \model\ overcomes mode collapse under cell line holdout, substantially outperforms all evaluated baselines on candidate and cross-modality retrieval with near-linear scaling in context diversity, and outperforms competing methods on transcriptional response prediction across both genetic and compound perturbations.

While \model\ establishes a flexible framework for perturbation modeling, several limitations point to clear next steps.
First, \model\ currently featurizes context from baseline CCLE expression. Richer descriptors such as mutational status, epigenetic state, and proteomic or metabolomic readouts could better capture effect modifiers beyond transcriptional similarity.
Second, gene KOs are represented as learned token embeddings and compounds as Morgan fingerprints; incorporating biological priors into these encoders (e.g., aggregated
gene embeddings \citep{presage,txpert, Schwartz2026}, pre-trained compound representations) may improve generalization to rare or out-of-vocabulary perturbations. 
Third, because non-parametric predictions are weighted combinations of measured signatures, \model\ is bounded by atlas coverage and cannot extrapolate beyond the reference convex hull.
At the same time, the empirical oracle draws from the same convex hull yet far outperforms all evaluated models, indicating substantial headroom to improve performance with the existing atlas. Pairing contrastive metric learning with learned retrieval weighting or parametric decoders offers a natural path to combine retrieval precision with out-of-hull extrapolation.
Finally, in our single-cell Perturb-seq evaluations, \model\ trains on condition-level pseudobulks with a linear response projector rather than modeling individual cells. While this lightweight formulation keeps training scalable and interpretable, moving to cell-level modeling with generative count decoders could better capture cellular heterogeneity and sharpen retrieval on noisy few-cell queries. 
Looking forward, as multi-context perturbation atlases grow, contrastive metric learners such as \model\ offer a flexible framework for indexing, querying, and transferring knowledge across expansive single-cell repositories, paving the way for high-throughput candidate prioritization and cross-context perturbation modeling at scale.

\section*{Code and Data Availability}
Code, pre-trained models, and cell-line context embeddings, and source data for all tables and figures are publicly available at \url{https://github.com/Genentech/CREST} and archived on Zenodo (\url{https://doi.org/10.5281/zenodo.25362653}). All analyzed datasets are publicly available from their original sources: LINCS L1000 profiles from CMap~\citep{subramanian2017l1000}, baseline expression and dependency data from CCLE/DepMap~\citep{barretina2012ccle,tsherniak2017achilles}, and single-cell Perturb-seq datasets and baseline rankings from their original publishers and~\citet{Schwartz2026}.

% \section*{Author Contributions}
% [PLACEHOLDER: Specify author contributions, e.g., A.W., D.R., M.S., and A.P.W. conceived the project; A.W. and A.P.W. designed the methodology and ran the experiments; D.R., M.S., and A.P.W. supervised the research; all authors analyzed the results and wrote the manuscript.]

% \section*{Acknowledgments}
% The funding for this project was provided by Genentech/Roche.
% [PLACEHOLDER: Add acknowledgments for colleagues, internal review, compute infrastructure, and funding.]

\section*{Competing Interests}
D.R., M.S., and A.P.W. are employees of Genentech and have equity in Roche. A.W. completed this work while employed at Genentech.
% [PLACEHOLDER: Confirm competing interests statement, e.g., D.R., M.S., and A.P.W. are employees of Genentech, Inc.\ and may hold Roche stock or stock options; A.W. completed this work while employed at Genentech, Inc.]

\bibliography{references}
\bibliographystyle{preprint}

\clearpage
\appendix
\setcounter{table}{0}
\renewcommand{\thetable}{S\arabic{table}}
\renewcommand{\theHtable}{appendix.\arabic{table}}

\setcounter{figure}{0}
\renewcommand{\thefigure}{S\arabic{figure}}
\renewcommand{\theHfigure}{appendix.\arabic{figure}}
\section{Model and Training Details}
\label{app:data}

\paragraph{Cellular context featurization and processing.}
Across all models, cellular context $c$ is featurized using baseline gene expression profiles $x_c$ from the Cancer Cell Line Encyclopedia (CCLE) \citep{barretina2012ccle}. To reduce dimensionality while preventing data leakage across splits, principal component analysis (PCA) is fit on the CCLE profiles of all cell lines except each split's validation and test lines, and we project all context profiles onto the first 512 principal components (PCs).

\paragraph{Model and training configuration.} 
Table~\ref{tab:impl} details the hyperparameter configuration of \model\ and its training pipeline. These settings are held constant across all five cell line holdout splits.

\textbf{Statistical tests.} Paired comparisons with \model\ use one-sided Wilcoxon signed-rank tests over the $15$ split\,$\times$\,held-out cell line pairs, the gene KO anchors for gene KO--compound matching, or the $12$ split\,$\times$\,held-out cell line pairs for novel compounds. Fractions of coherent MoA classes are compared by paired $t$-tests over the five splits (Table~\ref{tab:interpretability}b). Holm-Bonferroni correction was applied to each metric.

\begin{table}[htbp]
\centering
\small
\begin{tabular}{ll}
\toprule
Component & Setting \\
\midrule
Embedding dimension $d$ & $128$ \\
Cell line context & Top $512$ PCs of CCLE expression profiles \\
\quad encoder MLP & $512 \rightarrow 256 \rightarrow 128 \rightarrow 128$ \\
\quad block operations & LayerNorm, GELU, Dropout \\
Conditioner & Gated cross-attention \\
\quad context tokens $m$ & $64$ \\
\quad attention heads & $4$ \\
\quad query normalization & LayerNorm \\
\quad gate & Scalar, zero-initialization (ReZero) \\
Response projector & Householder-orthonormal \\
\quad initialization & PCA of training set responses \\
Objective & Symmetric InfoNCE \\
\quad temperature & Learned, $\log \tau_0 {=} -2.0$ \\
Optimizer / learning rate & Adam / $1\!\times\!10^{-3}$ \\
Batch size & $8192$ \\
Early stopping & Validation set Condition Retrieval@1, patience of $15$ epochs \\
Softmax-kNN predictors & Sweep over $k \in \{1,5,10,20,50,100\}$, $T \in \{0.03,0.1,0.3,\text{uniform}\}$ \\
                              & on validation Pearson $\Delta$ correlation and discrimination rank \\
                              & (per perturbation modality) \\
\bottomrule
\end{tabular}
\caption{\textbf{\model\ implementation and training configuration details.}}
\label{tab:impl}
\end{table}

\section{Response Projector Geometry}
\label{app:response_geometry}

Because $W \in \mathbb{R}^{d \times G}$ has orthonormal rows, it satisfies $W W^\top = I_d$. The symmetric matrix $P = W^\top W \in \mathbb{R}^{G \times G}$ defines an orthogonal projection operator onto the $d$-dimensional subspace spanned by the rows of $W$, denoted $\mathcal{S} = \text{row}(W)$. Any vector $s \in \mathcal{S}$ can be expressed as $s = W^\top x$ for some $x \in \mathbb{R}^d$, from which it follows that:
\begin{equation}
W^\top W s = W^\top W (W^\top x) = W^\top (W W^\top) x = W^\top x = s.
\end{equation}
Consequently, for any two vectors $s, s' \in \mathcal{S}$, the inner product of their projections in $\mathbb{R}^d$ equals their original inner product in $\mathbb{R}^G$:
\begin{equation}
\langle Ws, Ws' \rangle = (Ws)^\top (Ws') = s^\top (W^\top W s') = s^\top s' = \langle s, s' \rangle.
\end{equation}
Setting $s' = s$ establishes norm preservation $\|Ws\|_2 = \|s\|_2$, demonstrating that $W$ acts as an isometry on $\text{row}(W)$.

\section{Baseline Details}
\label{app:baselines}

\paragraph{Matched backbone regressors (MSE, wMSE).} These baselines share \model's exact architecture, replacing the non-parametric contrastive loss with a parametric regression loss on decoded expression profiles $\hat{s} = W^{\top} z$. Standard MSE minimizes unweighted reconstruction error: $\lVert W^{\top} z - s\rVert_2^2$. Following \citet{mejianeedles}, the wMSE objective scales gene-level errors by a leave-one-out vs.-rest specificity score:
\begin{equation}
\mathcal{L}_{\mathrm{wMSE}} = \left\| \sqrt{w} \odot (W^{\top} z - s) \right\|_2^2, 
\quad \text{where} \quad 
w = \mathrm{minmax}\left(\left| \frac{\bar{s}_p - \mu_{\mathrm{rest}}}{\sigma_{\mathrm{rest}}} \right|\right)^2.
\end{equation}
Here, $\bar{s}_p$ represents the mean expression profile for perturbation $p$, while $\mu_{\mathrm{rest}}$ and $\sigma_{\mathrm{rest}}$ are the mean and standard deviation across all remaining perturbations. This objective focuses optimization on genes that distinguish a perturbation from background variation rather than broadly responsive, non-specific targets. These models used the same hyperparameters and training configurations as \model\ (Appendix~\ref{app:data}), except for their objective functions and the use of validation set Pearson correlation as the early stopping criterion.

\paragraph{PertOmni-style encoder.}We replace \model's condition encoder $z^{(p,c)}$ with an architecture modeled after PertOmni~\citep{liu2026learning} using the inputs in Table~\ref{tab:pertomni_features}, while otherwise keeping all other model and training components identical to \model. Each perturbation modality uses a separate linear projection followed by a shared residual block (GELU, shared linear layer, residual connection, and layer normalization, without dropout). For text-derived features, each gene KO is assigned a single GO biological process~\citep{ashburner2000gene} via PertOmni's greedy exclusivity procedure over the MSigDB GO biological process collection~\citep{subramanian2005gene,liberzon2011molecular}, while cell line descriptions are generated from PertOmni's prompt using Qwen3-8B; both descriptions are then embedded with Qwen3-Embedding-8B~\citep{zhang2025qwen3}. Finally, GenePT embeddings~\citep{chen2023genept} are matched by gene symbol, with zero vectors assigned to the $23$ unmatched KO genes.
\input{tables/pertomni_features}

\paragraph{Non-neural regressors and tabular foundation model baselines (Ridge, Random Forest, XGBoost, TabICL).} Non-neural regressors \citep{hoerl1970ridge, breiman2001rf, chen2016xgboost} and the tabular foundation model TabICL \citep{palla2026tabular} map concatenated perturbation and cellular context vectors directly to target gene expression shifts without a shared embedding space. Across all evaluated models—including \model, matched backbones, classical regressors, and TabICL—cellular context is identically featurized using the top $512$ principal components of baseline CCLE gene expression profiles.
Compounds are represented using $2048$-bit Morgan fingerprints (radius $r=3$).
Gene knockout (KO) perturbations are featurized by first averaging their L1000 training expression profiles per knockout and then projecting these averaged profiles onto their top 256 principal components, aligning baseline data exposure with \model's perturbation token learning. To handle the high dimensionality of the transcriptional response output space, we follow the procedure used by \citet{palla2026tabular}, in which PCA is applied to the training set response profiles, the response profiles are projected onto the first 128 principal components, and a separate model is fit for each PCA component. Models are trained independently on the genetic and compound perturbations.

\paragraph{Context-blind reference baselines.} The global mean baseline predicts the unweighted average training response across all queries. The per-perturbation mean baseline predicts the mean response of the queried perturbation averaged across training cell lines, ignoring query context $c^\ast$.

\paragraph{Retrieval evaluations for baselines.} Because the non-neural regressors and TabICL baselines lack a joint metric space, their retrieval metrics are computed directly in \emph{expression space} using predicted transcriptional response profiles $\hat{s}$. For the matched backbone models (MSE, wMSE), evaluations were performed in the joint embedding space using $\cos(Ws, z)$. Because the Householder parametrization enforces orthonormal rows ($WW^\top = I$), the linear transformation $W$ acts as an isometry on the response subspace, rendering cosine similarity ranking metrics identical whether evaluated in embedding space or decoded expression space.

\paragraph{Oracle for transcriptional response prediction.} The oracle baseline defines an empirical performance ceiling for retrieval-based prediction by evaluating an ideal retriever with access to ground-truth test profiles. 
For each test profile $s_{\text{test}}$ in a cellular context with reference mean $\bar{s}_{\text{ref}}$, the oracle computes the target shift $d_{\text{test}} = s_{\text{test}} - \bar{s}_{\text{ref}}$. Candidates consist of all training profiles $s_{\text{train}, j}$ across the reference atlas cell lines, shifted with respect to the test context reference: $d_{\text{train}, j} = s_{\text{train}, j} - \bar{s}_{\text{ref}}$. Candidates are ranked by Pearson $\Delta$ correlation to $d_{\text{test}}$ over the target gene set to align with the evaluation metric.
The oracle prediction $\hat{s}$ is the unweighted average of the raw training profiles corresponding to the top-$k$ candidates. We set $k=10$, as averaging across multiple shift-matched training profiles reduces profile-level noise and provides a robust performance ceiling for retrieval-based prediction. Predictions are then evaluated against ground truth using standard Pearson $\Delta$ correlation.

\paragraph{PCA-$k$NN.} PCA-$k$NN is a retrieval baseline that requires no training. 
Compounds are represented by Morgan fingerprints, reduced to $256$ principal components fit on the training rows. The perturbation and context blocks are each standardized on the training rows of their modality, $\ell_2$-normalized, and concatenated, so that the cosine similarity between two conditions equals the mean of the two block cosines. Each query is then compared by cosine similarity with the training conditions of its own modality, and its prediction is the softmax-weighted average of the responses of its $k$ nearest training conditions (Equation~\ref{eq:knn}), with $k$ and $T$ selected on the validation cell line.

\paragraph{Latent Additive.} We train and evaluate PerturBench's Latent Additive model~\citep{wu2026perturbench} using its original implementation and training procedure, with early stopping on validation loss. \model's inputs are supplied through the model's embedding inputs: the control input is the $512$-PC CCLE context (Appendix~\ref{app:data}), and the perturbation input concatenates a one-hot encoding of the gene KOs with \model's compound fingerprint. We use PerturBench's published \texttt{op3} configuration on every split. Of the five configurations PerturBench publishes, \texttt{op3} was tuned for compound perturbation transfer across cell types (the OP3 PBMC dataset), the setting closest to ours.

\section{Retrieval Accuracy Stratified by Perturbation Modality}
\label{app:retrieval}
Table~\ref{tab:retrieval_appendix} reports candidate retrieval accuracy by perturbation modality.
\input{tables/retrieval_appendix}

\FloatBarrier
\section{Robustness to Hyperparameters}
\label{app:hyperparameters}
\input{tables/robustness}

\FloatBarrier
\section{Retrieval of Structurally Novel Compounds}
\label{app:compound_generalization}
\input{tables/ood_compounds}
\label{app:impl_ood_compounds}
A test compound is structurally novel in a split if it is measured in no training line of the split and its maximum Tanimoto similarity to any training compound is at most $0.4$. Queries are ranked against the true condition and $999$ negatives sampled from the split's compound test conditions, and are pooled within each split before averaging over splits.

\section{Retrieval Performance and Similarity of Held-Out Cell Lines to the Training Panel}
\label{app:cell_similarity}
\input{figures/fig_cellline_ood_retrieval}
Figure~\ref{fig:cellline_ood_retrieval} evaluates how candidate retrieval performance relates to cellular context similarity. For each held-out cell line, similarity is defined as its maximum Pearson correlation with any of the split's $87$ training lines in CCLE baseline expression ($\log_2(\mathrm{TPM}+1)$, DepMap 24Q4) over the $5{,}000$ genes most variable across those training lines. \model's Condition Retrieval@10 (embedding space), averaged over modalities, is averaged per held-out line over the three splits holding it out; the reported association is the Pearson correlation over the five line means.

\FloatBarrier
\section{Response Projector Weight Analysis}
\label{app:encoder_interpretability}

To evaluate the response projector $W \in \mathbb{R}^{128 \times 10174}$ across the five cross-validation splits, each output gene was ranked by a consensus importance score, calculated as its mean column norm $\|W_{:, g}\|_2$ across splits. This score reflects each gene's rotation-invariant contribution $(W^\top W)_{g,g}$ to the $128$-dimensional subspace. Based on this consensus gene ranking, pathway enrichment was performed against the 2023 Gene Ontology (GO) Biological Processes release \citep{ashburner2000gene, aleksander2025gene} using Preranked GSEA in GSEApy \citep{fang2023gseapy, subramanian2005gene} (default parameters; $10{,}174$ readout genes as background). 
Genes with the highest consensus weight importance in the response projector $W$ are predominantly enriched for perturbation-driven signaling and cell-cycle control, led by regulation of protein serine/threonine kinase activity ($\text{NES} = 3.15$), with positive regulation of protein Ser/Thr kinase activity ($\text{NES} = 2.74$) and positive regulation of mitotic cell-cycle phase transition ($\text{NES} = 2.99$). Conversely, widespread common-mode functions are de-emphasized, including cytoplasmic translation ($\text{NES} = -3.55$, $\text{FDR}\ q = 0.001$).

\section{Cross-Context Biological Coherence of Response Projections}
\label{app:moa_coherence}
To evaluate whether \model's learned response projector captures meaningful biology, we analyze the cross-cell-line similarity of compound perturbations sharing the same mechanism of action (MoA) in the test set. We expect that if a model organizes representations around profile-separating biological mechanisms, compounds within the same functional class should exhibit higher mutual similarity across distinct cell lines than expected by chance. We evaluate four response representations: \model's response projections $z^{(s)} = Ws$, matched-backbone response projections trained with MSE and wMSE losses, and unprojected raw response profiles $s$. Evaluating projections through the response matrix $W$ allows direct comparison between \model\ and architecturally matched regression backbones across the five cross-validation splits.

For an MoA class $S$ comprising $k$ compounds, cross-cell-line coherence measures the average pairwise cosine similarity between \emph{different} compounds measured in \emph{different} cell lines. Specifically, for every pair of distinct compounds ($i \neq j$) across all pairs of distinct cell lines ($a < b$), we compute the cosine similarity of their response projections and average across all $3k(k-1)$ valid pairs: $C(S) \;=\; \frac{1}{3k(k-1)} \sum_{a < b} \sum_{i \neq j} \cos\!\left(z^{(s)}_{i,a},\, z^{(s)}_{j,b}\right)$.
Self-comparison pairs ($i = j$) are explicitly excluded so that an MoA class scores highly only when distinct drugs sharing a mechanism resemble one another across cell lines rather than when a single drug merely resembles itself.

To assess whether an observed coherence score $C(S)$ is statistically significant, we construct an empirical null distribution for each class size $k$ by drawing $N_{\text{null}} = 50{,}000$ random $k$-compound sets from the annotated compound universe. Empirical $p$-values are computed as the proportion of null draws yielding a coherence score at least as extreme as $C(S)$, incorporating a standard pseudo-count correction: $p \;=\; \frac{1 \;+\; \sum_{m=1}^{N_{\text{null}}} \mathbf{1}\!\left(C\big(S_{\text{null}}^{(m)}\big) \ge C(S)\right)}{N_{\text{null}} + 1}$, where $\mathbf{1}(\cdot)$ is the indicator function evaluating to $1$ when the condition holds and $0$ otherwise.

\FloatBarrier

\section{Gene KO--Compound Matching}
\label{app:drug_target}
\label{app:impl_phenocopy}
Each query (anchor) is the measured L1000 consensus signature of the KO of gene $g$ in held-out cell line $c$, restricted to targets expressed in $c$ (CCLE $\log_2(\mathrm{TPM}+1) \geq 1$) and dependencies of $c$ (DepMap CRISPR gene effect $\leq -0.5$; \citealp{tsherniak2017achilles}). It is ranked against $1{,}000$ compounds profiled in $c$: one positive whose LINCS L1000 metadata lists $g$ among at most three targets, and $999$ negatives sampled without replacement from the annotated compounds of $c$ not annotated to $g$. Candidates are scored and ranked by cosine similarity. \model, the PertOmni-style encoder, and the matched backbones compare $W s_{\mathrm{KO}}$ with the compound's $z^{(p,c)}$, and the other models compare $s_{\mathrm{KO}}$ with their predicted compound response in $c$, with PCA-$k$NN retrieving compound neighbors only.

\FloatBarrier

\section{Transcriptional Response Prediction Evaluation on L1000 Landmark Genes}
\label{app:systema_landmark}
Table~\ref{tab:systema_landmark} extends Table~\ref{tab:systema_main} and reports cross-context transcriptional response prediction performance evaluated on only the L1000 landmark genes.
\input{tables/systema_landmark}

\FloatBarrier
\section{Per-Cell Line Transcriptional Response Prediction Breakdown}
\label{app:percell}
Table~\ref{tab:systema_percell} reports Pearson $\Delta$ correlation for each of the five held-out cell lines (A375, A549, MCF7, HT29, PC3; each held out in three splits).

\input{tables/systema_percell}

\FloatBarrier
\section{Transcriptional Response Prediction Performance and Similarity of Held-Out Cell Lines to the Training Panel}
\label{app:cell_similarity_pearson}
\input{figures/fig_cellline_ood_pearson}
Figure~\ref{fig:cellline_ood_pearson} evaluates how response prediction accuracy relates to cellular context similarity. For each held-out cell line, similarity is defined as its maximum Pearson correlation with any of the split's $87$ training lines in CCLE baseline expression ($\log_2(\mathrm{TPM}+1)$, DepMap 24Q4) over the $5{,}000$ genes most variable across those training lines. \model's Pearson $\Delta$ (validation-selected readout), averaged over modalities, is averaged per held-out line over the three splits holding it out; the reported association is the Pearson correlation over the five line means.

\FloatBarrier

\section{Matched Backbones Read Out by Softmax-\texorpdfstring{$k$}{k}NN Retrieval}
\label{app:knn_readouts}
\input{tables/knn_readouts}
\FloatBarrier

\FloatBarrier
\section{Reference Atlas Coverage}
\label{app:atlas_coverage}

\label{app:impl_atlas_coverage}
We take the top-$50$ reference atlas neighbors of each held-out query under \model's readout ($z^{(p,c)}$ against $W s_j$). A neighbor carries the query's perturbation if it has the same identifier and modality. 
Same-perturbation overlap is the median Jaccard similarity over all pairs of queries for one perturbation in two different held-out lines, pooled within each split and modality; different-perturbation overlap is the mean Jaccard similarity over $20{,}000$ random query pairs drawn within each held-out line and modality (pairs sharing a perturbation discarded), pooled within each split and modality.
\input{tables/neighbor_same_pert}

\FloatBarrier
\section{Retrieval and Predictive Accuracy Scale with Context Diversity (Additional Evaluations)}
\label{app:scalegenesets}
\label{app:impl_scaling}
For Figures~\ref{fig:scaling} and~\ref{fig:scaling-genesets}, we construct nested training subsets for each split and modality by randomly ordering the training cell lines and taking the first $1, 4, 8,$ and $12$ gene KO lines alongside the first $6, 22, 38,$ and $60$ compound lines. This yields subsets of $7, 26, 46,$ and $72$ cell line--modality pairs (out of $92$ in the full training set), while keeping held-out cell lines, queries, and negatives identical across all sizes. At each subset size, we retrain \model, the matched backbones, and the PertOmni-style encoder, alongside random forest as the strongest-performing non-neural baseline across our evaluations. All retrieval-based readouts continue to query the full reference atlas with $(k, T)$ selected on the validation set (Appendix~\ref{app:data}).

\input{figures/fig_scaling_appendix}

\FloatBarrier
\section{Context Diversity versus Training-Set Size}
\label{app:diversity}
\label{app:impl_diversity}
In the scaling analysis (Section~\ref{sec:results-scale}), adding training cell lines also adds training profiles, so context diversity and training-set size increase together. To separate the two, we train gene KO-only \model\ models in which the number of training profiles is held fixed while the number of cell lines they are drawn from varies. For each split, we take the six training cell lines with at least $4{,}000$ gene KO profiles, put them in a random order, and draw a fixed random set of $4{,}000$ KOs measured in all six lines. Each KO is then assigned to $r$ distinct lines among the first $L$ lines in this order such that every line receives a similar number of KOs. This yields $N = 4{,}000\,r$ training profiles for every combination of $r, L \in \{1, 2, 3, 6\}$ with $L \geq r$. Configurations with the same $r$ therefore share the same KOs and the same $N$, and differ only in how many cell lines the profiles come from. As a reference, we also train a model on all gene KO profiles from the $15$ gene KO training lines. All models use \model's training configuration except for a batch size of $512$.
\input{tables/diversity}

\FloatBarrier
\section{Perturb-seq Inverse Retrieval Benchmark Details}
\label{app:expert_bench}

\paragraph{Benchmark formulation and data splits.}
We adopt the inverse perturbation retrieval benchmark of \citet{Schwartz2026}, which evaluates the recovery of the causal CRISPRi perturbation from small groups of $\le 10$ perturbed single cells across $1,157$ candidate perturbations. While the full benchmark comprises $22$ single-cell CRISPRi datasets across $12$ cross-validation folds holding out entire cell lines, cell types, stimulation conditions, or human donors, we train and evaluate on the $20$ permissively licensed datasets obtained at single-cell resolution from their original publishers, excluding the two X-Atlas datasets (HCT116 and HEK293T) \citep{huang2025x} due to their CC BY-NC-SA 4.0 license. Accordingly, we evaluate across the $10$ remaining folds (omitting folds that hold out only the excluded X-Atlas datasets), evaluating all baselines on the exact same test groups across the $20$ included datasets.

\paragraph{Preprocessing, query construction, and leakage prevention.}
All datasets are aligned to ExPert's $3,096$-gene separability panel. For each dataset, we reproduce ExPert's quality-control (QC) pipeline. Test query cell groups matching the released group sizes ($\le 10$ cells per group) are sampled from the single-cell count matrices. Each single query cell $i$ from dataset $d$ is transformed as $s_i = \log(1 + \text{CP10k}_i) - \bar{c}_d$, where $\bar{c}_d$ is the mean $\log(1 + \text{CP10k})$ profile across QC-passing control cells of dataset $d$. To prevent data leakage in each fold, held-out datasets are excluded, every QC-passing query cell is removed from every dataset, and $20$ non-query cells per $(\text{perturbation}, \text{dataset})$ pair are held back as a validation set prior to profile aggregation. Each $(\text{perturbation}, \text{dataset})$ training profile is then computed as the mean of $s_i$ across its remaining QC-passing training cells, aligning the training signature with the average query cell representation.

\paragraph{Context featurization and training.}
\model\ retains the base architecture and training setup of Appendix~\ref{app:data}, differing only in the following settings: (i) cellular context $c$ is featurized by projecting control-cell pseudobulks onto a PCA basis fitted exclusively on each fold's training datasets; (ii) the embedding dimension is increased to $d=2048$; and (iii) models are trained via symmetric InfoNCE with batch size $1,024$ for $150$ epochs without early stopping, halving the initial learning rate ($1 \times 10^{-3}$) after $5$ epochs without validation improvement and retaining the checkpoint with the highest validation top-1 accuracy. ExPert trains on $19.5$ million individual cells with a zero-inflated negative binomial decoder, knockdown efficiency weighting, and external gene priors. In contrast, \model\ trains solely on condition-level response profiles without generative decoders or external priors.

\paragraph{Inference and evaluation.}
At inference, each control-centered query cell $s_i$ in dataset $d$ is projected via $z^{(s)}_i = W s_i$ and scored by cosine similarity against condition embeddings $z^{(p, c_d)}$ across all $1,157$ candidate perturbations. Per-cell scores are averaged across the cells in each group, and the true perturbation is ranked following ExPert's protocol. Baseline results for all comparison methods are obtained directly from ExPert's released tables (Zenodo 10.5281/zenodo.23742338) and evaluated on the exact same dataset-by-fold combinations and cell groups. Metrics (Recall@1, Recall@10, MRR, F1, and AUROC) are computed per dataset-by-fold combination and averaged equally across matched combinations within the OOD regime. Paired fold-level differences between \model\ and each baseline are evaluated via one-sided Wilcoxon signed-rank tests across folds, Holm-corrected across the four primary metrics per comparison.

\input{tables/expert_fig2a_perfold}

\end{document}

%% file: math_commands.tex
\usepackage{amsmath,amsfonts,bm}

\def\eqref#1{equation~\ref{#1}}

\def\1{\bm{1}}

\DeclareMathAlphabet{\mathsfit}{\encodingdefault}{\sfdefault}{m}{sl}
\SetMathAlphabet{\mathsfit}{bold}{\encodingdefault}{\sfdefault}{bx}{n}

%% file: tables/retrieval.tex
\begin{table}[htbp]
\centering
\resizebox{0.7\textwidth}{!}{%
\begin{tabular}{lccc}
\toprule
& \multicolumn{3}{c}{Retrieval accuracy ($\uparrow$)} \\
\cmidrule(lr){2-4}
Model & Condition@10 & Perturbation@10 & Context@1 \\
\midrule
\textbf{\model} & $\mathbf{0.582}_{\pm0.035}$ & $\mathbf{0.558}_{\pm0.030}$ & $\mathbf{0.480}_{\pm0.077}$ \\
Matched backbone (MSE) & $0.048_{\pm0.011}$ & $0.050_{\pm0.011}$ & $0.335_{\pm0.006}$ \\
Matched backbone (wMSE) & $0.071_{\pm0.009}$ & $0.071_{\pm0.010}$ & $0.338_{\pm0.009}$ \\
\midrule
PertOmni-style encoder & $0.206_{\pm0.017}$ & $0.210_{\pm0.012}$ & $0.368_{\pm0.029}$ \\
PCA-$k$NN & $0.181_{\pm0.007}$ & $0.181_{\pm0.007}$ & $0.324_{\pm0.009}$ \\
\midrule
Latent Additive (PerturBench) & $0.093_{\pm0.017}$ & $0.091_{\pm0.013}$ & $0.366_{\pm0.013}$ \\
Ridge regression & $0.106_{\pm0.004}$ & $0.105_{\pm0.003}$ & $0.338_{\pm0.006}$ \\
Random forest & $0.144_{\pm0.016}$ & $0.143_{\pm0.017}$ & $0.332_{\pm0.009}$ \\
XGBoost & $0.123_{\pm0.007}$ & $0.122_{\pm0.008}$ & $0.342_{\pm0.008}$ \\
TabICL & $0.109_{\pm0.005}$ & $0.110_{\pm0.006}$ & $0.335_{\pm0.010}$ \\
\midrule
\textit{Random predictor} & $0.010$ & $0.010$ & $0.333$ \\
\bottomrule
\end{tabular}}
\caption{\textbf{Candidate retrieval accuracy across five cell line holdout splits.} Condition and perturbation retrieval rank the true match among $1{,}000$ candidates; context retrieval ranks the three held-out cell lines. \model\ and the PertOmni-style encoder retrieve in their embedding space, while other models retrieve with their predicted profiles. Values are the mean\,$\pm$\,SD over five splits.}
\label{tab:retrieval}
\end{table}

%% file: tables/interpretability.tex
\begin{table}[t]
\centering
\footnotesize
\setlength{\tabcolsep}{0pt}%
\begin{minipage}[t]{177pt}
\centering
\textbf{(a)} Response projector GO enrichment\\[2pt]
\begin{tabular*}{\linewidth}{@{\extracolsep{\fill}}lr}
\toprule
GO Biological Process\vphantom{\shortstack{Retrieval@100\\($\uparrow$)}} & NES \\
\midrule
Reg.\ of protein Ser/Thr kinase activity & $+3.15^{*}$ \\
Mitotic sister chromatid segregation & $+3.12^{*}$ \\
\parbox[t]{\dimexpr\linewidth-34pt\relax}{\raggedright\hangindent=1em\hyphenpenalty=10000 Pos.\ reg.\ of mitotic cell cycle phase transition\strut} & $+2.99^{*}$ \\
Neg.\ reg.\ of anoikis & $+2.89^{*}$ \\
\midrule
Cytoplasmic translation & $-3.55^{*}$ \\
Potassium ion transmembrane transport & $-2.70^{*}$ \\
Potassium ion transport & $-2.66^{*}$ \\
Peptide biosynthetic process & $-2.53^{*}$ \\
\bottomrule
\end{tabular*}\\[6pt]
\textbf{(b)} Cross-cell-line MoA coherence (\%, $\uparrow$)\\[2pt]
\begin{tabular*}{\linewidth}{@{\extracolsep{\fill}}cccc}
\toprule
& \multicolumn{2}{c}{Matched backbone} & \\
\cmidrule(lr){2-3}
\textbf{\model} & (MSE) & (wMSE) & Raw response \\
\midrule
$\mathbf{61.4}_{\pm4.2}$ & $25.1_{\pm2.6}$ & $23.9_{\pm2.6}$ & $26.3_{\pm3.1}$ \\
\bottomrule
\end{tabular*}
\end{minipage}\hfill%
\begin{minipage}[t]{\dimexpr\textwidth-187pt\relax}
\centering
\textbf{(c)} Gene KO--compound matching\\[2pt]
\renewcommand{\arraystretch}{1.31}%
\begin{tabular*}{\linewidth}{@{\extracolsep{\fill}}lcc}
\toprule
Model & \shortstack{Retrieval@100\\($\uparrow$)} & \shortstack{MRR\\($\uparrow$)} \\
\midrule
\textbf{\model} & $\mathbf{0.395}_{\pm0.019}$ & $\mathbf{0.072}_{\pm0.003}$ \\
Matched backbone (MSE) & $0.199_{\pm0.019}$ & $0.016_{\pm0.008}$ \\
Matched backbone (wMSE) & $0.230_{\pm0.015}$ & $0.022_{\pm0.006}$ \\
\midrule
PertOmni-style encoder & $0.335_{\pm0.025}$ & $0.070_{\pm0.009}$ \\
PCA-$k$NN & $0.264_{\pm0.017}$ & $0.051_{\pm0.010}$ \\
\midrule
Latent Additive & $0.225_{\pm0.021}$ & $0.028_{\pm0.007}$ \\
Ridge regression & $0.191_{\pm0.015}$ & $0.032_{\pm0.006}$ \\
Random forest & $0.248_{\pm0.026}$ & $0.039_{\pm0.005}$ \\
XGBoost & $0.226_{\pm0.012}$ & $0.041_{\pm0.005}$ \\
TabICL & $0.215_{\pm0.021}$ & $0.033_{\pm0.005}$ \\
\midrule
\textit{Random predictor} & $0.100$ & $0.007$ \\
\bottomrule
\end{tabular*}
\end{minipage}
\caption{\textbf{Biological structure of \model's response space.} \textbf{(a)} Top GO Biological Process terms (Preranked GSEA NES) for genes with the highest and lowest consensus importance in the response projector $W$; $^{*}$FDR $q < 0.05$. \textbf{(b)} Percentage of compound MoA classes with significant cross-cell-line coherence. \textbf{(c)} Retrieval of the compound targeting a held-out gene KO among $1{,}000$ compounds profiled in the same cell line. Mean\,$\pm$\,SD over five cross-validation splits.}
\label{tab:interpretability}\label{tab:phenocopy}
\end{table}

%% file: figures/fig_moa_coherent_umap.tex
\begin{figure}[t]
\centering
\includegraphics[width=\linewidth]{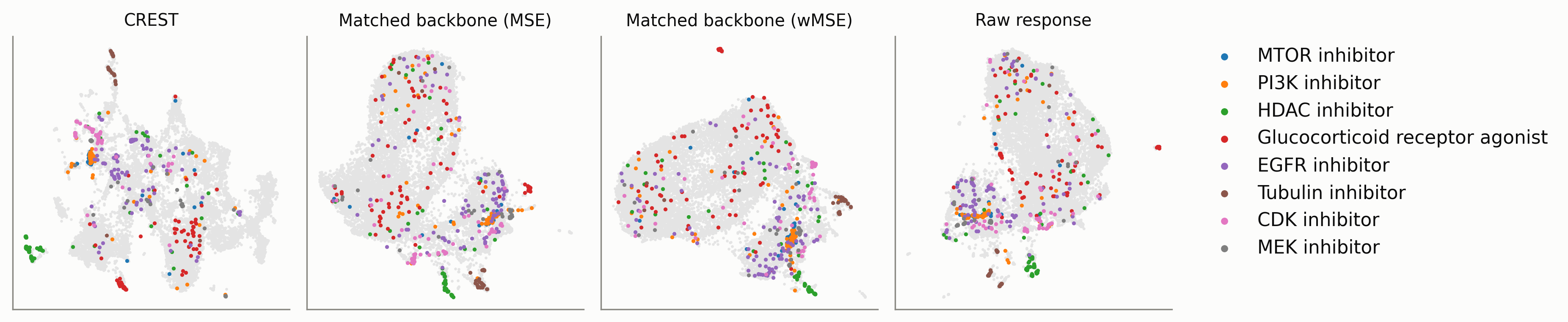}
\caption{\textbf{UMAP visualization of compound response embeddings.} UMAP projections of test set compound responses across representations. Colored points highlight a representative set of MoAs.}
\label{fig:moa_coherent_umap}
\end{figure}

%% file: tables/systema_main.tex
\begin{table}[htbp]
\centering
\resizebox{0.75\textwidth}{!}{%
\begin{tabular}{lcccc}
\toprule
& \multicolumn{2}{c}{Pearson $\Delta$ correlation ($\uparrow$)} & \multicolumn{2}{c}{Discrimination rank ($\downarrow$)} \\
\cmidrule(lr){2-3}\cmidrule(lr){4-5}
Model & Gene-KO & Compound & Gene-KO & Compound \\
\midrule
\textbf{\model} & $\mathbf{0.180}_{\pm0.020}$ & $\mathbf{0.184}_{\pm0.011}$ & $0.241_{\pm0.015}$ & $0.295_{\pm0.010}$ \\
Matched backbone (MSE) & $0.092_{\pm0.025}$ & $0.121_{\pm0.034}$ & $0.420_{\pm0.040}$ & $0.407_{\pm0.020}$ \\
Matched backbone (wMSE) & $0.130_{\pm0.025}$ & $0.126_{\pm0.012}$ & $0.344_{\pm0.021}$ & $0.371_{\pm0.010}$ \\
\midrule
PertOmni-style encoder + $k$NN & $0.069_{\pm0.023}$ & $0.140_{\pm0.009}$ & $0.396_{\pm0.041}$ & $0.354_{\pm0.005}$ \\
PCA-$k$NN & $0.155_{\pm0.014}$ & $0.142_{\pm0.010}$ & $0.242_{\pm0.012}^{*}$ & $0.308_{\pm0.007}$ \\
\midrule
Latent Additive (PerturBench) & $0.149_{\pm0.024}$ & $0.144_{\pm0.011}$ & $0.333_{\pm0.022}$ & $0.391_{\pm0.009}$ \\
Ridge regression & $0.163_{\pm0.014}$ & $0.034_{\pm0.005}$ & $0.261_{\pm0.011}$ & $0.466_{\pm0.002}$ \\
Random forest & $0.173_{\pm0.020}$ & $0.118_{\pm0.037}$ & $0.290_{\pm0.013}$ & $0.395_{\pm0.028}$ \\
XGBoost & $0.177_{\pm0.019}^{*}$ & $0.091_{\pm0.020}$ & $0.289_{\pm0.012}$ & $0.449_{\pm0.008}$ \\
TabICL & $0.138_{\pm0.018}$ & $0.095_{\pm0.013}$ & $0.316_{\pm0.019}$ & $0.406_{\pm0.011}$ \\
\midrule
Per-perturbation mean & $0.159_{\pm0.013}$ & $0.154_{\pm0.008}$ & $\mathbf{0.234}_{\pm0.011}^{*}$ & $\mathbf{0.282}_{\pm0.009}^{*}$ \\
Global mean & $-0.008_{\pm0.002}$ & $0.014_{\pm0.009}$ & $0.500_{\pm0.000}$ & $0.500_{\pm0.000}$ \\
Oracle & $0.543_{\pm0.007}$ & $0.534_{\pm0.004}$ & $0$ & $0$ \\
\bottomrule
\end{tabular}}
\caption{\textbf{Cross-context transcriptional response prediction across five cell line holdout splits.} Pearson $\Delta$ correlation and discrimination rank by perturbation modality. \model, the PertOmni-style encoder, and PCA-$k$NN predict by softmax-weighted $k$NN over the same reference atlas. Values are the mean\,$\pm$\,SD over five splits; the oracle's discrimination rank is $0$ by construction. $^{*}$Not significantly worse than \model\ (one-sided Wilcoxon signed-rank test, Holm-corrected $p \ge 0.05$).}
\label{tab:systema_main}
\end{table}

%% file: figures/fig_scaling.tex
\begin{figure}[t]
\centering
\includegraphics[width=\textwidth]{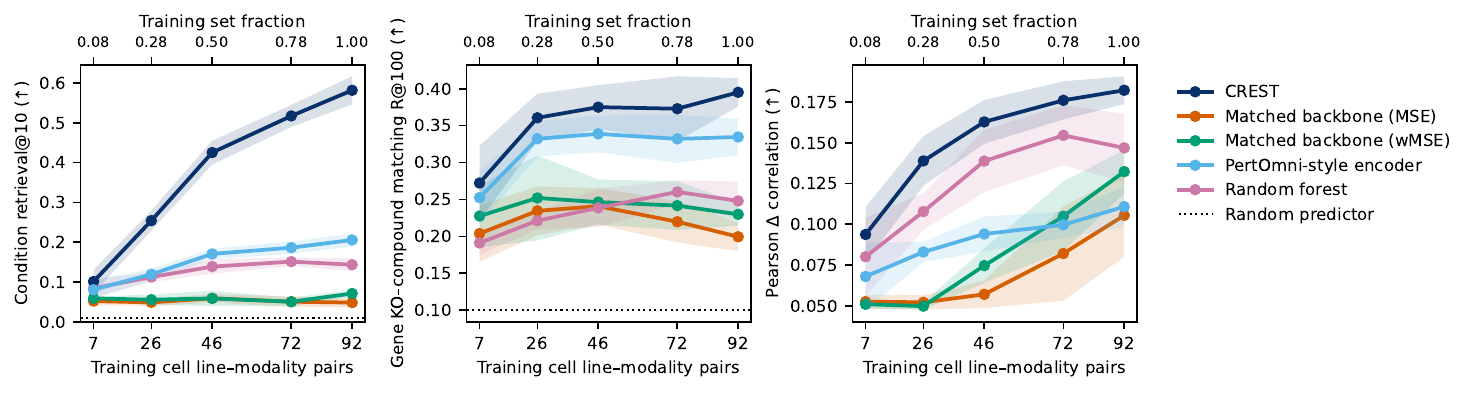}
\caption{\textbf{Data scaling with a fixed reference atlas.} Condition Retrieval@10, gene KO--compound matching Retrieval@100 (compounds unmeasured in the held-out line) and Pearson $\Delta$ versus the number of training cell line--modality pairs (nested subsets). Atlas-based predictions use the full reference atlas at every size. Points: mean over five splits; bands: $\pm$1 SD; dotted: random predictor.}
\label{fig:scaling}
\end{figure}

%% file: tables/expert_fig2a_main.tex
\begin{table}[htbp]
\centering
\small\resizebox{\ifdim\width>\textwidth\textwidth\else\width\fi}{!}{%
\begin{tabular}{lccccc}
\toprule
Method & Recall@1 ($\uparrow$) & Recall@10 ($\uparrow$) & MRR ($\uparrow$) & F1 ($\uparrow$) & AUROC ($\uparrow$) \\
\midrule
\model & $0.234_{\pm0.105}$ & $0.395_{\pm0.137}$ & $0.291_{\pm0.115}$ & $0.193_{\pm0.097}$ & $0.820_{\pm0.081}$ \\
ExPert & $0.295_{\pm0.187}$ & $0.460_{\pm0.209}$ & $0.354_{\pm0.193}$ & $0.251_{\pm0.175}$ & $0.838_{\pm0.094}$ \\
\midrule
Fingerprint (per dataset) & $0.130_{\pm0.101}$ & $0.201_{\pm0.115}$ & $0.158_{\pm0.107}$ & $0.112_{\pm0.092}$ & $0.617_{\pm0.086}$ \\
Centroid & $0.084_{\pm0.047}$ & $0.187_{\pm0.074}$ & $0.122_{\pm0.055}$ & $0.064_{\pm0.038}$ & $0.725_{\pm0.065}$ \\
Linear regression & $0.032_{\pm0.019}$ & $0.097_{\pm0.044}$ & $0.057_{\pm0.028}$ & $0.017_{\pm0.012}$ & $0.677_{\pm0.060}$ \\
Fingerprint (merged) & $0.055_{\pm0.040}$ & $0.076_{\pm0.045}$ & $0.066_{\pm0.042}$ & $0.041_{\pm0.034}$ & $0.529_{\pm0.027}$ \\
CellOT & $0.017_{\pm0.015}$ & $0.069_{\pm0.049}$ & $0.038_{\pm0.027}$ & $0.011_{\pm0.011}$ & $0.631_{\pm0.085}$ \\
GenePert & $0.009_{\pm0.003}$ & $0.053_{\pm0.010}$ & $0.028_{\pm0.005}$ & $0.005_{\pm0.002}$ & $0.632_{\pm0.050}$ \\
scGPT & $0.008_{\pm0.007}$ & $0.042_{\pm0.021}$ & $0.021_{\pm0.010}$ & $0.004_{\pm0.005}$ & $0.575_{\pm0.022}$ \\
XGBoost & $0.004_{\pm0.004}$ & $0.041_{\pm0.018}$ & $0.019_{\pm0.008}$ & $0.002_{\pm0.003}$ & $0.656_{\pm0.055}$ \\
Scouter & $0.003_{\pm0.002}$ & $0.037_{\pm0.009}$ & $0.018_{\pm0.004}$ & $0.000_{\pm0.000}$ & $0.627_{\pm0.039}$ \\
GEARS & $0.001_{\pm0.001}$ & $0.018_{\pm0.007}$ & $0.011_{\pm0.003}$ & $0.000_{\pm0.000}$ & $0.555_{\pm0.039}$ \\
Frequency & $0.002_{\pm0.000}$ & $0.013_{\pm0.003}$ & $0.009_{\pm0.002}$ & $0.000_{\pm0.000}$ & $0.573_{\pm0.071}$ \\
\textit{Random predictor} & $0.000_{\pm0.000}$ & $0.000_{\pm0.000}$ & $0.002_{\pm0.000}$ & $0.000_{\pm0.000}$ & $0.500_{\pm0.000}$ \\
\bottomrule
\end{tabular}}
\caption{\textbf{Single-cell perturbation retrieval on held-out datasets.} Given a query group of up to $10$ perturbed single cells from an unseen cellular context (held-out cell line, stimulation state, or donor), models recover the causal perturbation by ranking all $1{,}157$ candidate CRISPRi perturbations (\citet{Schwartz2026} benchmark). Values are the mean\,$\pm$\,SD over $10$ cross-validation folds.}
\label{tab:expert_fig2a}
\end{table}

%% file: tables/pertomni_features.tex
\begin{table}[htbp]
\centering
\small\resizebox{\ifdim\width>\textwidth\textwidth\else\width\fi}{!}{%
\begin{tabular}{lll}
\toprule
Input & PertOmni & PertOmni-style encoder (ours) \\
\midrule
Cell line & LLM summary (PertOmni prompt), proprietary text embedding & Same prompt; Qwen3-8B summary; Qwen3-Embedding-8B ($4{,}096$-d) \\
Gene knockout & GenePT $\Vert$ embedding of assigned GO:BP description & Same (GenePT, $3{,}072$-d $\Vert$ Qwen3-Embedding-8B of the GO:BP description, $4{,}096$-d) \\
Compound & Embedding of curated drug notes $\Vert$ dose & Morgan count fingerprint ($2{,}048$ bits, radius $3$) $\Vert$ dose ($10\,\mu$M) \\
Fusion & Concatenation + per-modality projection head, shared last layer, $128$-d & Same \\
Objective / training & PertOmni's & \model's (unchanged) \\
\bottomrule
\end{tabular}%
}
\caption{\textbf{Inputs of the PertOmni-style encoder.} Only the encoder of perturbation--context conditions changes; the response projection, objective, and training follow \model\ (Appendix~\ref{app:data}).}
\label{tab:pertomni_features}
\end{table}

%% file: tables/retrieval_appendix.tex
\begin{table}[htbp]
\centering
\small\resizebox{\ifdim\width>\textwidth\textwidth\else\width\fi}{!}{%
\begin{tabular}{lcccccc}
\toprule
& \multicolumn{3}{c}{Gene-KO retrieval accuracy ($\uparrow$)} & \multicolumn{3}{c}{Compound retrieval accuracy ($\uparrow$)} \\
\cmidrule(lr){2-4}\cmidrule(lr){5-7}
Model & Cond.@10 & Pert.@10 & Context@1 & Cond.@10 & Pert.@10 & Context@1 \\
\midrule
\textbf{\model} & $\mathbf{0.608}_{\pm0.030}$ & $\mathbf{0.584}_{\pm0.030}$ & $\mathbf{0.483}_{\pm0.079}$ & $\mathbf{0.429}_{\pm0.032}$ & $\mathbf{0.406}_{\pm0.022}$ & $\mathbf{0.477}_{\pm0.086}$ \\
Matched backbone (MSE) & $0.042_{\pm0.008}$ & $0.042_{\pm0.008}$ & $0.335_{\pm0.012}$ & $0.047_{\pm0.016}$ & $0.048_{\pm0.015}$ & $0.334_{\pm0.004}$ \\
Matched backbone (wMSE) & $0.050_{\pm0.008}$ & $0.049_{\pm0.008}$ & $0.344_{\pm0.012}$ & $0.070_{\pm0.008}$ & $0.069_{\pm0.009}$ & $0.333_{\pm0.011}$ \\
\midrule
PertOmni-style encoder & $0.108_{\pm0.011}$ & $0.125_{\pm0.010}$ & $0.282_{\pm0.037}$ & $0.246_{\pm0.026}$ & $0.244_{\pm0.016}$ & $0.455_{\pm0.074}$ \\
PCA-$k$NN & $0.150_{\pm0.009}$ & $0.150_{\pm0.009}$ & $0.311_{\pm0.017}$ & $0.165_{\pm0.008}$ & $0.162_{\pm0.008}$ & $0.337_{\pm0.008}$ \\
\midrule
Latent Additive (PerturBench) & $0.065_{\pm0.016}$ & $0.062_{\pm0.012}$ & $0.370_{\pm0.016}$ & $0.088_{\pm0.011}$ & $0.086_{\pm0.009}$ & $0.362_{\pm0.011}$ \\
Ridge regression & $0.127_{\pm0.008}$ & $0.127_{\pm0.009}$ & $0.332_{\pm0.007}$ & $0.048_{\pm0.002}$ & $0.048_{\pm0.001}$ & $0.344_{\pm0.008}$ \\
Random forest & $0.117_{\pm0.007}$ & $0.120_{\pm0.010}$ & $0.329_{\pm0.021}$ & $0.121_{\pm0.021}$ & $0.121_{\pm0.021}$ & $0.335_{\pm0.006}$ \\
XGBoost & $0.122_{\pm0.011}$ & $0.120_{\pm0.011}$ & $0.345_{\pm0.013}$ & $0.075_{\pm0.005}$ & $0.076_{\pm0.004}$ & $0.338_{\pm0.005}$ \\
TabICL & $0.092_{\pm0.009}$ & $0.093_{\pm0.009}$ & $0.334_{\pm0.023}$ & $0.098_{\pm0.006}$ & $0.099_{\pm0.006}$ & $0.336_{\pm0.005}$ \\
\midrule
\textit{Random predictor} & $0.010$ & $0.010$ & $0.333$ & $0.010$ & $0.010$ & $0.333$ \\
\bottomrule
\end{tabular}}
\caption{\textbf{Candidate retrieval accuracy by perturbation modality.} Condition (Cond.), perturbation (Pert.) and context retrieval as in Table~\ref{tab:retrieval}, scored separately for gene-KO and compound queries. Values are the mean\,$\pm$\,SD over five splits.}
\label{tab:retrieval_appendix}
\end{table}

%% file: tables/robustness.tex
\begin{table}[htbp]
\centering
\small\resizebox{\ifdim\width>\textwidth\textwidth\else\width\fi}{!}{%
\begin{tabular}{lc}
\toprule
Model and setting & Condition Retrieval@10 ($\uparrow$) \\
\midrule
\model, $d{=}128$ (default) & $0.582_{\pm0.035}$ \\
\quad $d{=}64$ & $0.543_{\pm0.038}$ \\
\quad $d{=}256$ & $0.597_{\pm0.035}$ \\
\midrule
Matched backbone (MSE), $d{=}128$ (default) & $0.048_{\pm0.011}$ \\
\quad $d{=}64$ & $0.063_{\pm0.016}$ \\
\quad $d{=}256$ & $0.046_{\pm0.005}$ \\
\midrule
Matched backbone (wMSE), $d{=}128$ (default) & $0.071_{\pm0.009}$ \\
\quad $d{=}64$ & $0.064_{\pm0.011}$ \\
\quad $d{=}256$ & $0.077_{\pm0.009}$ \\
\midrule
PertOmni-style encoder, $d{=}128$ (default) & $0.206_{\pm0.017}$ \\
\quad $d{=}64$ & $0.177_{\pm0.012}$ \\
\quad $d{=}256$ & $0.236_{\pm0.025}$ \\
\midrule
Ridge regression, $\alpha{=}10$ (default) & $0.106_{\pm0.004}$ \\
\quad $\alpha{=}1$ & $0.106_{\pm0.004}$ \\
\quad $\alpha{=}100$ & $0.106_{\pm0.004}$ \\
\midrule
Random forest, unlimited depth (default) & $0.144_{\pm0.016}$ \\
\quad max depth $10$ & $0.067_{\pm0.005}$ \\
\quad max depth $20$ & $0.100_{\pm0.007}$ \\
\midrule
XGBoost, max depth $6$ (default) & $0.123_{\pm0.007}$ \\
\quad max depth $3$ & $0.104_{\pm0.007}$ \\
\midrule
TabICL, $8$ estimators (default) & $0.109_{\pm0.005}$ \\
\quad $32$ estimators & $0.110_{\pm0.005}$ \\
\bottomrule
\end{tabular}%
}
\caption{\textbf{Robustness to hyperparameters.} Condition Retrieval@10 of each model at its default setting and at alternative settings of its main hyperparameter (indented). Values are the mean\,$\pm$\,SD over five splits.}
\label{tab:robustness}
\end{table}

%% file: tables/ood_compounds.tex
\begin{table}[htbp]
\centering
\small\resizebox{\ifdim\width>\textwidth\textwidth\else\width\fi}{!}{%
\begin{tabular}{lcc}
\toprule
Model & Condition Retrieval@10 ($\uparrow$) & Condition Retrieval@100 ($\uparrow$) \\
\midrule
\textbf{\model} & $\mathbf{0.026}_{\pm0.020}$ & $\mathbf{0.244}_{\pm0.102}$ \\
Matched backbone (MSE) & $0.020_{\pm0.012}^{*}$ & $0.109_{\pm0.069}$ \\
Matched backbone (wMSE) & $0.010_{\pm0.007}^{*}$ & $0.136_{\pm0.042}^{*}$ \\
\midrule
PertOmni-style encoder & $0.019_{\pm0.011}^{*}$ & $0.171_{\pm0.090}^{*}$ \\
PCA-$k$NN & $0.024_{\pm0.012}^{*}$ & $0.135_{\pm0.070}$ \\
\midrule
Latent Additive (PerturBench) & $0.026_{\pm0.005}^{*}$ & $0.145_{\pm0.063}^{*}$ \\
Ridge regression & $0.014_{\pm0.011}^{*}$ & $0.139_{\pm0.006}^{*}$ \\
Random forest & $0.007_{\pm0.013}^{*}$ & $0.097_{\pm0.023}^{*}$ \\
XGBoost & $0.015_{\pm0.014}^{*}$ & $0.154_{\pm0.024}^{*}$ \\
TabICL & $0.004_{\pm0.004}^{*}$ & $0.077_{\pm0.016}$ \\
\midrule
\textit{Random predictor} & $0.010$ & $0.100$ \\
\bottomrule
\end{tabular}}
\caption{\textbf{Retrieval of structurally novel compounds.} Test compounds absent from training with maximum Tanimoto similarity $\le 0.4$ to every training compound ($865$ compound--cell line queries), ranked among $1{,}000$ candidate conditions. Values are the mean\,$\pm$\,SD over five splits. $^{*}$Not significantly worse than \model\ (one-sided paired Wilcoxon signed-rank test over split\,$\times$\,held-out line units, Holm-corrected $p \ge 0.05$)}
\label{tab:ood_compounds}
\end{table}

%% file: figures/fig_cellline_ood_retrieval.tex
\begin{figure}[htbp]
\centering
\includegraphics[width=0.55\textwidth]{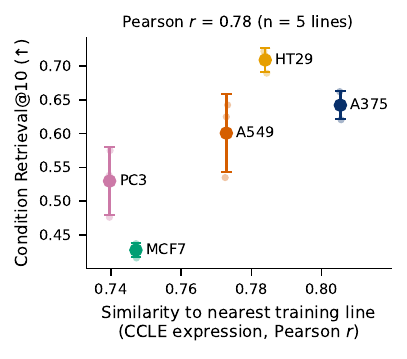}
\caption{\textbf{\model\ Condition Retrieval@10 on held-out cell lines versus similarity to the training lines.} Similarity is the maximum Pearson correlation of baseline CCLE expression with any training line, over the $5{,}000$ genes most variable across the training lines. Markers and bars show the mean\,$\pm$\,SD over the three splits holding out each line; faint dots, individual splits.}
\label{fig:cellline_ood_retrieval}
\end{figure}

%% file: tables/systema_landmark.tex
\begin{table}[htbp]
\centering
\small\resizebox{\ifdim\width>\textwidth\textwidth\else\width\fi}{!}{%
\begin{tabular}{lcc}
\toprule
& \multicolumn{2}{c}{Pearson $\Delta$ correlation ($\uparrow$)} \\
\cmidrule(lr){2-3}
Model & Gene-KO & Compound \\
\midrule
\textbf{\model} & $\mathbf{0.202}_{\pm0.018}$ & $\mathbf{0.212}_{\pm0.011}$ \\
Matched backbone (MSE) & $0.089_{\pm0.027}$ & $0.127_{\pm0.034}$ \\
Matched backbone (wMSE) & $0.119_{\pm0.020}$ & $0.110_{\pm0.015}$ \\
\midrule
PertOmni-style encoder + $k$NN & $0.084_{\pm0.026}$ & $0.165_{\pm0.012}$ \\
PCA-$k$NN & $0.186_{\pm0.013}$ & $0.174_{\pm0.011}$ \\
\midrule
Latent Additive (PerturBench) & $0.148_{\pm0.023}$ & $0.157_{\pm0.010}$ \\
Ridge regression & $0.188_{\pm0.015}$ & $0.062_{\pm0.009}$ \\
Random forest & $0.186_{\pm0.019}$ & $0.139_{\pm0.037}$ \\
XGBoost & $0.188_{\pm0.018}$ & $0.109_{\pm0.016}$ \\
TabICL & $0.154_{\pm0.019}$ & $0.121_{\pm0.014}$ \\
\midrule
Per-perturbation mean & $0.192_{\pm0.012}$ & $0.188_{\pm0.010}$ \\
Global mean & $-0.004_{\pm0.001}$ & $0.045_{\pm0.008}$ \\
\midrule
Oracle & $0.485_{\pm0.011}$ & $0.483_{\pm0.004}$ \\
\bottomrule
\end{tabular}}
\caption{\textbf{Cross-context transcriptional response prediction on the $978$ L1000 landmark genes.} Pearson $\Delta$ correlation over the directly measured landmark genes, by perturbation modality; models as in Table~\ref{tab:systema_main}. Values are the mean\,$\pm$\,SD over five splits.}
\label{tab:systema_landmark}
\end{table}

%% file: tables/systema_percell.tex
\begin{table}[htbp]
\centering
\small\resizebox{\ifdim\width>\textwidth\textwidth\else\width\fi}{!}{%
\begin{tabular}{lccccc}
\toprule
& \multicolumn{5}{c}{Pearson $\Delta$ correlation ($\uparrow$) by held-out cell line} \\
\cmidrule(lr){2-6}
Model & A375 & A549 & MCF7 & HT29 & PC3 \\
\midrule
\multicolumn{6}{l}{\textit{Gene-KO}} \\
\midrule
\textbf{\model} & $0.210_{\pm0.012}$ & $\mathbf{0.243}_{\pm0.010}$ & $0.147_{\pm0.005}$ & $\mathbf{0.160}_{\pm0.003}$ & $\mathbf{0.138}_{\pm0.005}$ \\
Matched backbone (MSE) & $0.149_{\pm0.004}$ & $0.111_{\pm0.029}$ & $0.065_{\pm0.015}$ & $0.062_{\pm0.017}$ & $0.072_{\pm0.009}$ \\
Matched backbone (wMSE) & $0.172_{\pm0.009}$ & $0.181_{\pm0.007}$ & $0.101_{\pm0.017}$ & $0.101_{\pm0.008}$ & $0.095_{\pm0.006}$ \\
\midrule
PertOmni-style encoder + $k$NN & $0.078_{\pm0.026}$ & $0.109_{\pm0.009}$ & $0.055_{\pm0.036}$ & $0.040_{\pm0.014}$ & $0.063_{\pm0.004}$ \\
PCA-$k$NN & $0.178_{\pm0.003}$ & $0.200_{\pm0.018}$ & $0.137_{\pm0.003}$ & $0.140_{\pm0.002}$ & $0.117_{\pm0.002}$ \\
\midrule
Latent Additive (PerturBench) & $0.182_{\pm0.005}$ & $0.215_{\pm0.022}$ & $0.127_{\pm0.002}$ & $0.120_{\pm0.013}$ & $0.102_{\pm0.004}$ \\
Ridge regression & $0.187_{\pm0.003}$ & $0.210_{\pm0.017}$ & $0.144_{\pm0.003}$ & $0.144_{\pm0.001}$ & $0.132_{\pm0.002}$ \\
Random forest & $0.210_{\pm0.004}$ & $0.230_{\pm0.012}$ & $0.146_{\pm0.002}$ & $0.146_{\pm0.000}$ & $0.134_{\pm0.003}$ \\
XGBoost & $\mathbf{0.216}_{\pm0.005}$ & $0.231_{\pm0.018}$ & $\mathbf{0.147}_{\pm0.001}$ & $0.152_{\pm0.001}$ & $0.137_{\pm0.004}$ \\
TabICL & $0.161_{\pm0.025}$ & $0.186_{\pm0.037}$ & $0.114_{\pm0.003}$ & $0.118_{\pm0.004}$ & $0.111_{\pm0.003}$ \\
\midrule
Per-perturbation mean & $0.182_{\pm0.002}$ & $0.200_{\pm0.016}$ & $0.141_{\pm0.003}$ & $0.145_{\pm0.001}$ & $0.128_{\pm0.002}$ \\
Global mean & $-0.007_{\pm0.000}$ & $-0.003_{\pm0.000}$ & $-0.012_{\pm0.000}$ & $-0.011_{\pm0.000}$ & $-0.008_{\pm0.000}$ \\
\midrule
Oracle & $0.557_{\pm0.000}$ & $0.555_{\pm0.001}$ & $0.539_{\pm0.001}$ & $0.528_{\pm0.001}$ & $0.538_{\pm0.000}$ \\
\midrule
\multicolumn{6}{l}{\textit{Compound}} \\
\midrule
\textbf{\model} & $\mathbf{0.215}_{\pm0.009}$ & $\mathbf{0.157}_{\pm0.014}$ & $\mathbf{0.176}_{\pm0.010}$ & $\mathbf{0.208}_{\pm0.004}$ & $\mathbf{0.165}_{\pm0.014}$ \\
Matched backbone (MSE) & $0.173_{\pm0.001}$ & $0.099_{\pm0.028}$ & $0.093_{\pm0.032}$ & $0.120_{\pm0.044}$ & $0.124_{\pm0.009}$ \\
Matched backbone (wMSE) & $0.155_{\pm0.009}$ & $0.107_{\pm0.001}$ & $0.107_{\pm0.022}$ & $0.142_{\pm0.012}$ & $0.120_{\pm0.011}$ \\
\midrule
PertOmni-style encoder + $k$NN & $0.168_{\pm0.011}$ & $0.126_{\pm0.006}$ & $0.132_{\pm0.011}$ & $0.154_{\pm0.003}$ & $0.117_{\pm0.004}$ \\
PCA-$k$NN & $0.170_{\pm0.006}$ & $0.121_{\pm0.007}$ & $0.128_{\pm0.006}$ & $0.164_{\pm0.004}$ & $0.125_{\pm0.007}$ \\
\midrule
Latent Additive (PerturBench) & $0.179_{\pm0.012}$ & $0.128_{\pm0.009}$ & $0.124_{\pm0.016}$ & $0.156_{\pm0.007}$ & $0.131_{\pm0.001}$ \\
Ridge regression & $0.048_{\pm0.004}$ & $0.011_{\pm0.007}$ & $0.041_{\pm0.006}$ & $0.026_{\pm0.003}$ & $0.043_{\pm0.001}$ \\
Random forest & $0.196_{\pm0.002}$ & $0.133_{\pm0.001}$ & $0.126_{\pm0.004}$ & $-0.010_{\pm0.003}$ & $0.142_{\pm0.010}$ \\
XGBoost & $0.154_{\pm0.008}$ & $0.095_{\pm0.005}$ & $0.087_{\pm0.005}$ & $0.027_{\pm0.010}$ & $0.095_{\pm0.004}$ \\
TabICL & $0.111_{\pm0.020}$ & $0.081_{\pm0.003}$ & $0.087_{\pm0.010}$ & $0.106_{\pm0.024}$ & $0.089_{\pm0.010}$ \\
\midrule
Per-perturbation mean & $0.176_{\pm0.004}$ & $0.137_{\pm0.001}$ & $0.140_{\pm0.012}$ & $0.175_{\pm0.001}$ & $0.141_{\pm0.011}$ \\
Global mean & $0.051_{\pm0.001}$ & $0.005_{\pm0.001}$ & $-0.002_{\pm0.001}$ & $0.011_{\pm0.001}$ & $0.003_{\pm0.001}$ \\
\midrule
Oracle & $0.536_{\pm0.001}$ & $0.522_{\pm0.003}$ & $0.546_{\pm0.004}$ & $0.532_{\pm0.001}$ & $0.536_{\pm0.003}$ \\
\bottomrule
\end{tabular}}
\caption{\textbf{Per-cell line cross-context transcriptional response prediction.} Pearson $\Delta$ correlation by held-out cell line and perturbation modality; models as in Table~\ref{tab:systema_main}. Values are the mean\,$\pm$\,SD over the three splits holding out each line.}
\label{tab:systema_percell}
\end{table}

%% file: figures/fig_cellline_ood_pearson.tex
\begin{figure}[htbp]
\centering
\includegraphics[width=0.55\textwidth]{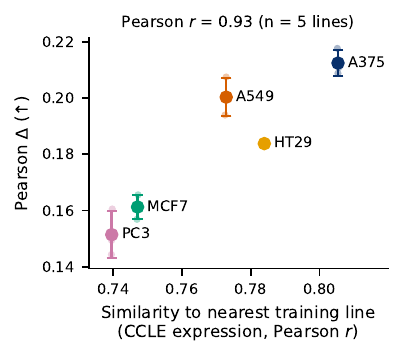}
\caption{\textbf{\model\ Pearson $\Delta$ on held-out cell lines versus similarity to the training lines.} Similarity is the maximum Pearson correlation of baseline CCLE expression with any training line, over the $5{,}000$ genes most variable across the training lines. Markers and bars show the mean\,$\pm$\,SD over the three splits holding out each line; faint dots, individual splits.}
\label{fig:cellline_ood_pearson}
\end{figure}

%% file: tables/knn_readouts.tex
\begin{table}[htbp]
\centering
\small\resizebox{\ifdim\width>\textwidth\textwidth\else\width\fi}{!}{%
\begin{tabular}{lcccc}
\toprule
& \multicolumn{2}{c}{Pearson $\Delta$ correlation ($\uparrow$)} & \multicolumn{2}{c}{Discrimination rank ($\downarrow$)} \\
\cmidrule(lr){2-3}\cmidrule(lr){4-5}
Model & Gene-KO & Compound & Gene-KO & Compound \\
\midrule
\model & $0.180_{\pm0.020}$ & $0.184_{\pm0.011}$ & $0.241_{\pm0.015}$ & $0.295_{\pm0.010}$ \\
\midrule
Matched backbone (MSE) + $k$NN, expression-space keys & $0.060_{\pm0.042}$ & $0.077_{\pm0.046}$ & $0.437_{\pm0.035}$ & $0.427_{\pm0.030}$ \\
Matched backbone (MSE) + $k$NN, code-space keys & $0.064_{\pm0.041}$ & $0.085_{\pm0.042}$ & $0.435_{\pm0.037}$ & $0.422_{\pm0.027}$ \\
Matched backbone (wMSE) + $k$NN, expression-space keys & $0.119_{\pm0.028}$ & $0.112_{\pm0.015}$ & $0.378_{\pm0.016}$ & $0.394_{\pm0.009}$ \\
Matched backbone (wMSE) + $k$NN, code-space keys & $0.124_{\pm0.026}$ & $0.124_{\pm0.014}$ & $0.365_{\pm0.018}$ & $0.385_{\pm0.009}$ \\
\bottomrule
\end{tabular}}
\caption{\textbf{Matched backbones read out by atlas retrieval.} Pearson $\Delta$ correlation and discrimination rank with \model's softmax-$k$NN readout, retrieving neighbors with decoded profiles (expression-space keys) or embeddings (code-space keys); \model\ is shown for reference. Values are the mean\,$\pm$\,SD over five splits.}
\label{tab:knn_readouts}
\end{table}

%% file: tables/neighbor_same_pert.tex
\begin{table}[htbp]
\centering
\small\resizebox{\ifdim\width>\textwidth\textwidth\else\width\fi}{!}{%
\begin{tabular}{lcc}
\toprule
 & Gene KO & Compound \\
\midrule
Top-1 neighbor is the query's perturbation, measured in another cell line & $0.989_{\pm0.003}$ & $0.534_{\pm0.055}$ \\
\midrule
Top-50 neighbor overlap (Jaccard), same perturbation in two held-out cell lines & $0.367_{\pm0.087}$ & $0.341_{\pm0.118}$ \\
Top-50 neighbor overlap (Jaccard), different perturbations in the same held-out cell line & $0.002_{\pm0.000}$ & $0.007_{\pm0.001}$ \\
\bottomrule
\end{tabular}%
}
\caption{\textbf{Which atlas profiles \model\ retrieves.} \emph{Top-1}: fraction of held-out queries whose nearest atlas profile carries the query's perturbation. \emph{Overlap}: Jaccard similarity of top-$50$ neighbor sets for the same perturbation in two held-out lines or different perturbations in one line. Values are the mean\,$\pm$\,SD over five splits.}
\label{tab:neighbor_same_pert}
\end{table}

%% file: figures/fig_scaling_appendix.tex
\begin{figure}[h!]
\centering
\includegraphics[width=\textwidth]{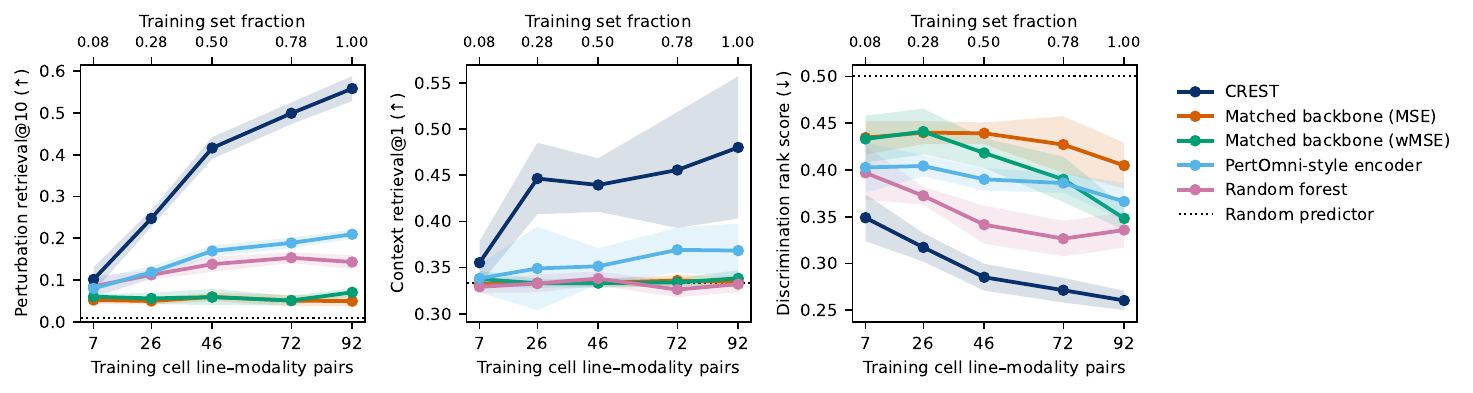}
\caption{\textbf{Further scaling metrics.} Perturbation Retrieval@10, Context Retrieval@1 and discrimination rank versus the number of training cell line--modality pairs, for the models and nested subsets of Figure~\ref{fig:scaling}. Atlas-based predictions use the full reference atlas at every size. Points: mean over five splits; bands: $\pm$1 SD; dotted: random predictor.}
\label{fig:scaling-genesets}
\end{figure}

%% file: tables/diversity.tex
\begin{table}[htbp]
\centering
\small\resizebox{\ifdim\width>\textwidth\textwidth\else\width\fi}{!}{%
\begin{tabular}{llcccc}
\toprule
Observations per KO & $N$ & $L{=}1$ & $L{=}2$ & $L{=}3$ & $L{=}6$ \\
\midrule
$r{=}1$ & $4{,}000$ & $0.036_{\pm0.002}$ & $0.036_{\pm0.002}$ & $0.036_{\pm0.003}$ & $0.040_{\pm0.002}$ \\
$r{=}2$ & $8{,}000$ & -- & $0.111_{\pm0.006}$ & $0.122_{\pm0.011}$ & $0.130_{\pm0.005}$ \\
$r{=}3$ & $12{,}000$ & -- & -- & $0.205_{\pm0.018}$ & $0.236_{\pm0.019}$ \\
$r{=}6$ & $24{,}000$ & -- & -- & -- & $0.396_{\pm0.026}$ \\
all lines, all data & $34{,}672\text{--}35{,}534$ & \multicolumn{4}{c}{$0.434_{\pm0.025}$} \\
\bottomrule
\end{tabular}%
}
\caption{\textbf{Context diversity at a fixed number of training observations.} Condition Retrieval@10 of gene-KO-only \model\ models trained on the same $4{,}000$ KOs, each observed in $r$ cell lines spread over $L$ training lines. Values are the mean\,$\pm$\,SD over five splits.}
\label{tab:diversity}
\end{table}

%% file: tables/expert_fig2a_perfold.tex
\begin{table}[htbp]
\centering
\small\resizebox{\ifdim\width>\textwidth\textwidth\else\width\fi}{!}{%
\begin{tabular}{ll ccc ccc}
\toprule
 & & \multicolumn{3}{c}{Recall@10 ($\uparrow$)} & \multicolumn{3}{c}{MRR ($\uparrow$)} \\
\cmidrule(lr){3-5}\cmidrule(lr){6-8}
Fold & Held-out datasets & \model & ExPert & Fingerprint (per dataset) & \model & ExPert & Fingerprint (per dataset) \\
\midrule
0 & Marson donor 2; HepG2 & 0.359 & 0.344 & 0.128 & 0.254 & 0.250 & 0.084 \\
1 & Marson donor 4; RPE-1 & 0.334 & 0.349 & 0.138 & 0.240 & 0.250 & 0.090 \\
2 & Marson donor 3; Jurkat & 0.276 & 0.299 & 0.113 & 0.185 & 0.220 & 0.078 \\
3 & Marson donor 1; Wong (TeloHAEC) & 0.292 & 0.300 & 0.113 & 0.219 & 0.210 & 0.082 \\
4 & K562 (two screens) & 0.399 & 0.445 & 0.145 & 0.286 & 0.319 & 0.104 \\
6 & Mali (iPSC) & 0.183 & 0.227 & 0.109 & 0.121 & 0.142 & 0.087 \\
8 & Zhuang (hESC) & 0.391 & 0.381 & 0.180 & 0.281 & 0.280 & 0.131 \\
9 & Marson resting (all donors) & 0.570 & 0.739 & 0.297 & 0.438 & 0.599 & 0.256 \\
10 & Marson stimulated 48\,h (all donors) & 0.542 & 0.747 & 0.375 & 0.409 & 0.617 & 0.317 \\
11 & Marson stimulated 8\,h (all donors) & 0.602 & 0.770 & 0.410 & 0.478 & 0.658 & 0.352 \\
\midrule
\multicolumn{2}{l}{Mean\,$\pm$\,SD over folds} & $0.395_{\pm0.137}$ & $0.460_{\pm0.209}$ & $0.201_{\pm0.115}$ & $0.291_{\pm0.115}$ & $0.354_{\pm0.193}$ & $0.158_{\pm0.107}$ \\
\bottomrule
\end{tabular}}
\caption{\textbf{Inverse perturbation retrieval on held-out datasets, per fold.} Recall@10 and MRR as in Table~\ref{tab:expert_fig2a}; values are the mean over the fold's held-out dataset-by-fold combinations. Fingerprint (per dataset) is the strongest method other than \model\ and ExPert. Folds 5 and 7 hold out only the X-Atlas datasets and are not evaluated.}
\label{tab:expert_fig2a_perfold}
\end{table}